\documentclass[sigconf]{acmart}

\usepackage{booktabs}
\usepackage{tabularx}
\usepackage{ragged2e}
\usepackage{array}

\copyrightyear{2027}
\acmYear{2027}
\setcopyright{cc}
\setcctype{by}
\acmConference[CHI '27]{Proceedings of the 2027 CHI Conference on Human Factors in Computing Systems}{May 10--14, 2027}{Pittsburgh, PA, USA}
\acmBooktitle{Proceedings of the 2027 CHI Conference on Human Factors in Computing Systems (CHI '27), May 10--14, 2027, Pittsburgh, PA, USA}
\acmDOI{10.1145/3856830.3876903}
\acmISBN{979-8-4007-3071-9/2027/05}

\begin{document}

\title{From Permission Grants to Agent Delegation: How Users Understand and Manage AI Agent Authorization}

\author{Yi Evie Zhang}
\affiliation{%
  \department{Siebel School of Computing and Data Science}
  \institution{University of Illinois Urbana Champaign}
  \city{Champaign}
  \state{Illinois}
  \country{United States}}
\email{yiz28@illinois.edu}

\author{Yujin Zhang}
\affiliation{%
  \department{Informatics}
  \institution{University of California, Irvine}
  \city{Irvine}
  \state{California}
  \country{United States}}
\email{yujinz16@uci.edu}

\author{Yuchen Wu}
\affiliation{%
  \department{Siebel School of Computing and Data Science}
  \institution{University of Illinois Urbana-Champaign}
  \city{Urbana}
  \state{Illinois}
  \country{United States}}
\email{yuchen80@illinois.edu}

\author{Yumeng Wang}
\affiliation{%
  \department{Siebel School of Computing and Data Science}
  \institution{University of Illinois Urbana-Champaign}
  \city{Urbana}
  \state{Illinois}
  \country{United States}}
\email{yumeng10@illinois.edu}

\author{Ge Wang}
\affiliation{%
  \department{Siebel School of Computing and Data Science}
  \institution{University of Illinois at Urbana-Champaign}
  \city{Champaign}
  \state{Illinois}
  \country{United States}}
\email{wangge@illinois.edu}

\renewcommand{\shortauthors}{Zhang et al.}

\begin{abstract}
Authorization is foundational to agent security, defining what agents may access and do on users' behalf. Yet how users understand and govern this authority remains underexplored. Guided by Human-Centered AI, we conducted a landscape analysis of 18 commercial web-based agents and interviews and co-design sessions with 14 participants. Commercial designs exhibited bundled permissions, limited disclosure, unclear revocation, and opaque data practices. Participants drew contextual boundaries around resources and actions, raised concerns about agents' unintended actions, and distinguished granting a capability from approving its use. They sought granular setup permissions alongside controls over agent behavior during execution. These findings frame authorization as ongoing human--agent authority delegation requiring contextual and revisable boundaries. We derive design implications such as protective defaults and consequence-aware oversight, and propose Human-Centered Agent Authorization as a research agenda.
\end{abstract}



\maketitle
\sloppy

\section{Introduction}

LLM-based agents are shifting from answering questions to acting on their users' behalf \cite{yao2022react, yang2025surveyaiagentprotocols}. This shift changes the relationship between users and AI: completing a task may require not only communicating one's goals, but also delegating authority over external services, data, and actions. To act on users' behalf, agents often request persistent access to services containing consequential personal and professional information, including email, calendars, files, code repositories, and financial records~\cite{yang2025surveyaiagentprotocols, xi2025rise, wu2026automating}. Users must therefore decide what authority to delegate, under what conditions, and how that authority should be governed as the agent acts. Unlike software whose permission requirements can be tied to predefined features, LLM agents dynamically select tools and actions while executing a task~\cite{feng2025levelsautonomyaiagents, masterman2024landscapeemergingaiagent}, making the boundaries and consequences of delegated access difficult to specify in advance.

This dynamic behavior strains inherited authorization models. OAuth and comparable protocols communicate predefined scopes, but do not by themselves capture the task-bounded and evolving delegation that agentic workflows require~\cite{hardt2012oauth, south2025identity}. Current implementations often request broad service-level scopes that persist beyond the initiating task, conflicting with the Principle of Least Privilege~\cite{saltzer1975protection}. Such access can be exploited through Indirect Prompt Injection, turning authorized capabilities toward unintended actions~\cite{greshake2023not, das2025security} and reproducing the ``Confused Deputy Problem''~\cite{hardy1988confused}. Even without explicit attacks, agents can drift from user goals or be deceived by manipulative interfaces~\cite{arike2025evaluating, backlund2025vending, levy2026st, tang2026dark}. Recent work has consequently proposed identity schemes, delegation protocols, and privilege-control frameworks to better constrain agent authority~\cite{south2025identity,hu2025agents, shi2025progent, zhu2025miniscope}.

Yet authorization is not only a technical problem of defining and enforcing what an agent may do; it is also an interaction problem of enabling people to understand and govern that authority~\cite{shneiderman2020human, capel2023human}. Less is known about how interfaces support users in granting, inspecting, adjusting, and revoking agent access. Prior HCI research has shown that users under-attend to permission requests~\cite{felt2012android}, experience privacy fatigue~\cite{choi2018role, keith2014privacy}, and habituate to repeated security warnings~\cite{vance2019fog}. Agent authorization compounds these challenges: a single grant may support many future tasks, persist across sessions, and authorize actions selected dynamically at runtime. The benefit of granting access is immediate and concrete, while its boundaries and downstream consequences can be difficult to understand or verify~\cite{kim2026here, liu2026privacy, pareek2026sensemaking, wang2025mental}. How, then, should agent authorization be designed to support meaningful user control?

We address this question through a human-centered view of agent authorization. Human-Centered AI (HAI) argues that systems should amplify human capability while preserving human agency, enabling high levels of automation without diminishing human control~\cite{shneiderman2022human, capel2023human}. Applied to authorization, this perspective treats users' capacity to understand and govern an agent's access as a design requirement in its own right, rather than a by-product of the protocols that implement it. We ask three research questions:

\begin{itemize}
\item \textbf{RQ1:} How do commercial web-based LLM agents implement authorization, and to what extent do their permission interfaces align with human-centered AI principles?
\item \textbf{RQ2:} How do users reason about and manage agent authorization, and what concerns and challenges do they face?
\item \textbf{RQ3:} What are users' expectations and design needs for maintaining control over agent authorization across its lifecycle?
\end{itemize}

To answer RQ1, we conducted a walkthrough-based landscape analysis~\cite{light2018walkthrough} of 18 commercially deployed web agents. We examined authorization from connection through revocation using HAI principles of transparency, human control, and privacy~\cite{fjeld2020principled, amershi2019guidelines}. We characterize tool-based and web browsing-based authorization paradigms and identify recurring problems with permission disclosure, bundled access, revocation, and data-use defaults. We further find that system-level permissions coexist with interaction-level controls that shape how capabilities are exercised without necessarily narrowing the underlying access scope.

Building on these patterns, we conducted interviews and co-design sessions with 14 participants to answer RQ2 and RQ3. Interview scenarios recreated authorization designs from the landscape analysis to elicit participants' interpretations, experiences, and design needs. For RQ2, we find that users reason about and manage authorization contextually, weighing factors such as perceived benefit, reversibility, the effort of verification, effects on other people, and data sensitivity when defining authorization boundaries. They were concerned about unintended and unseen actions, misrepresentation, and safeguards that depend on the model, and they struggled with ambiguous permission boundaries and limited visibility into agent behavior. When existing controls fell short, participants described limiting delegation and data exposure through their own practices and adjusting access as trust developed. For RQ3, participants expected permissions to be distinct from the approval of specific actions, the limits they set to be enforced deterministically, and agents' access and actions to be open to inspection. Their design ideas included selective and legible permissions, layered control across setup and use, and verifiable revocation.

Together, the studies reveal a mismatch between service-level grants and the contextual boundaries users seek to maintain. Participants distinguished granting a capability from approving its particular use. These findings support understanding agent authorization not as a static permission grant, but as an ongoing process of human--agent authority delegation. This process requires continuous interaction through which users establish, interpret, and revise the boundaries of delegated authority. It also shifts authorization from deterministic permission enforcement toward probabilistic, continuous alignment between agent behavior and user intent.

This work contributes: (1) a lifecycle analysis of commercial web-agent authorization, characterizing authorization paradigms and design patterns that limit human control; (2) an empirical account of participants' authorization reasoning, concerns, reported management practices, expectations, and design needs; and (3) design implications such as protective defaults and consequence-aware oversight, informing a Human-Centered Agent Authorization research agenda.

\section{Related Work and Background}
\subsection{Authorization and Permission Management}
\textit{Authorization}, also commonly known as access \textit{permission}~\cite{kizza2020access}, refers to the process of granting or denying an entity permission to access resources or perform actions, such as reading, modifying, or deleting data~\cite{fraser1997site, kim2017authentication, kizza2020access, bram2017exploring}. While authorization serves as a fundamental pillar of security \cite{kim2017authentication}, prior research highlights the fragility of this process. Applications are often over-privileged~\cite{felt2011android, felt2012android}, while users pay limited attention to permission requests and often struggle to understand them~\cite{felt2012android, alma1999Why}. Repeated and increasingly complex decisions can further produce privacy fatigue~\cite{choi2018role, keith2014privacy}, while habituation reduces the effectiveness of security warnings over time~\cite{vance2019fog, reeder2018Experience, ANDERSON20163}. These findings highlight the tension between security and usability: users consistently struggle to understand and manage their permissions. While this is a well-known issue in mobile and web platforms, autonomous AI agents make it significantly more complex by dynamically choosing and executing actions on the user's behalf \cite{feng2025levelsautonomyaiagents}, highlighting the need for further research.

\subsection{Challenges in Authorizing AI Agents}
Unlike traditional software executing predetermined API calls, AI agents leverage LLMs to autonomously reason, plan, and execute tasks ranging from web research to complex tool usage \cite{feng2025levelsautonomyaiagents, yang2025surveyaiagentprotocols, xi2025rise}.
This autonomy creates an authorization challenge because the specific permissions exercised during a task may not be fully known at design time~\cite{south2025identity}. This unpredictability exacerbates security risks like the ``Confused Deputy Problem'' \cite{hardy1988confused}, where agents can be manipulated via Indirect Prompt Injection \cite{greshake2023not} to abuse authorized capabilities \cite{zhan2024injecagent, alizadeh2025simple}. Since agents can be hijacked even through natural language \cite{das2025security}, existing protocols fail to guarantee continuous alignment with user constraints \cite{south2025delegation, south2025identity}. Moreover, such failures need not involve explicit attacks:
agents may drift from user objectives or be misled by
manipulative interfaces \cite{arike2025evaluating, backlund2025vending,
levy2026st, tang2026dark}. This creates an attack and failure surface where
agents may take harmful actions without users intending to authorize them \cite{das2025security, zhan2024injecagent, zhang2026authorizationbench}. The OpenID Foundation warns that current mechanisms cannot adequately constrain non-deterministic agent behavior \cite{south2025identity}. Despite these risks, research on agent authorization has largely focused on technical vulnerabilities and defenses \cite{sharma2026ac4aaccesscontrolagents, siu2026frameworkformalizingllmagent}. However, authorization is not just a technical problem, but an interaction space for users to understand and govern. Recent work has begun to call for greater consideration of user-centered perspectives. \citet{wang2026reframing} frame agent security as an agent--human interaction problem rather than a purely algorithmic one, while \citet{michael2026agents} argue that permission policies should reflect individual users' needs. The closest empirical work, \citet{wu2026automating}, shows that users' data permission decisions in AI agents are contextual and explores how these decisions might be predicted. However, this study centers on data access. Less is known about how current agent authorization designs introduce usability challenges, and how users actually reason about and manage broader permissions spanning both data and actions.

\subsection{User Studies on Human-Agent Interaction}

As LLM-based systems shift from conversational assistants toward autonomous agents, recent HCI research has begun to study human-agent interaction. Prior work has examined how involving users in an agent's planning and execution affects their trust~\cite{he2025plan}, when users want to intervene in or approve agent actions~\cite{zhou2026when,kim2026here}, how the timing and presentation of data-access decisions affect their willingness to share information~\cite{liu2026privacy,wang2014field}, and how transparency about agent behavior shapes their judgments of trustworthiness~\cite{pareek2026sensemaking}. Overall, human-agent interaction is a form of interaction in which users delegate goals to an agent that plans and executes actions on their behalf with varying degrees of autonomy~\cite{feng2025levelsautonomyaiagents,bansal2024challenges}. Users therefore act less as operators of a system and more as supervisors who oversee and intervene in its actions~\cite{horvitz1999principles,dhanorkar2026oversight}. However, less is known about how agents should be designed to support human control throughout the authorization lifecycle.

To surface users' needs, HCI researchers have increasingly used participatory and co-design methods to investigate how people envision interactions with emerging AI systems \cite{mastrianni2024aienhancedsensemakingexploringdesign, codesign2026Imteyaz}.
Rather than limiting users to evaluating predefined interfaces, these methods allow participants to articulate desired designs, boundaries, and forms of control.
Following this approach, we conduct a co-design session to see what designs users need to maintain meaningful control across the authorization lifecycle.

\subsection{Human-Centered AI and Human Control}
\label{sec:hai}
Human-Centered AI (HAI) emphasizes designing AI systems that enhance human capabilities while preserving human agency and control~\cite{capel2023human, shneiderman2020human}.
\citet{capel2023human} define it as AI that ``utilizes data to empower and enable its human users, while revealing its underlying values, biases, limitations, and the ethics of its data gathering and algorithms to foster ethical, interactive, and contestable use.'' Similarly, prior work holds that ``users must be able to evaluate, control, and even master complex tools that they do not completely understand''~\cite{ozmengaribay2023six, xu2019toward}.
Common HAI principles include transparency, human control of technology, privacy, accountability, and fairness~\cite{fjeld2020principled}.

Among HAI principles, human control is a long-standing concern of automation research~\cite{sheridan1978human, parasuraman2000model, horvitz1999principles}. Shneiderman's HAI framework treats human control and automation as two separate dimensions rather than a trade-off, so that a system can be highly automated and still remain under a high level of human control~\cite{shneiderman2020human, shneiderman2022human}. \citet{fjeld2020principled} defines human control as keeping important decisions subject to human review and designing systems so that people can intervene in what they do. A human who is nominally in the loop is not thereby in control~\cite{santoni2018meaningful}. Effective control requires that people can actually affect what the system does and have access to the information they need to judge it~\cite{sterz2024oversight}, and it cannot depend on vigilance that people are unable to sustain~\cite{bainbridge1983ironies}. Overall, this literature suggests that meaningful human control over AI systems requires that people can understand and intervene in a system's behavior without depending on constant vigilance.

\section{Landscape Analysis of Authorization in Commercial Web-Based Agents}
\label{sec:study1}
To understand how commercial AI agents currently implement authorization from the user's perspective, we conducted a pattern-oriented landscape analysis of 18 web-based agents. Our aim was to characterize the range of authorization designs users encounter rather than to estimate how frequently each occurs across the market. Adapting the walkthrough method~\cite{light2018walkthrough}, we examined how these systems present permissions, support user control, and handle data practices, evaluating alignment with Human-Centered AI (HAI) principles operationalized in Table~\ref{tab:framework_detailed}~\cite{fjeld2020principled, amershi2019guidelines}. This analysis produces a taxonomy of authorization paradigms and catalogs problematic patterns that informed the design of our subsequent user study.

\subsection{Operationalizing Human-Centered AI for Agent Authorization}
\label{sec:framework}

To the best of our knowledge, no established framework exists for evaluating how deployed agents present authorization to users. We therefore built one, following the heuristic-driven walkthrough approach common in HCI studies of commercial products~\cite{light2018walkthrough, nielsen1994usability, li2026privacycontrol}. We grounded it in the HAI position in Section~\ref{sec:hai} because we treat agent authorization as a human--AI interaction problem and not only as a security or privacy mechanism. Related frameworks emphasize particular aspects of it, such as data minimization and information flows in privacy by design and contextual integrity~\cite{cavoukian2011privacy,nissenbaum2004privacy} and users' comprehension of permission requests in usable security~\cite{felt2012android}. Our framework brings these considerations together at two levels: principles that state what authorization should achieve, and interface guidelines that state what to look for (Table~\ref{tab:framework_detailed}). It offers one perspective on agent authorization rather than a complete account.

We drew our principles from \citet{fjeld2020principled}, a synthesis of thirty-six AI governance documents into eight themes, which captures the principles on which these documents broadly agree.
We focused on the three themes relevant to users' understanding and control of agent access: \textit{Transparency}, \textit{Human Control of Technology}, and \textit{Privacy}. We set aside the other five because a walkthrough of the user-facing interface cannot assess them: \textit{Accountability} and \textit{Professional Responsibility} depend on organizational governance, such as audits and developer conduct; \textit{Safety and Security} requires adversarial testing of whether controls hold under attack; \textit{Fairness and Non-discrimination} concerns bias in model outputs rather than the granting of access; and \textit{Promotion of Human Values} is a general commitment that does not yield specific interface criteria.

Because these principles remain too abstract to evaluate directly at the interface level, we operationalized Transparency and Human Control with the Guidelines for Human--AI Interaction~\cite{amershi2019guidelines}, a widely cited set of guidelines that has been used to evaluate AI products~\cite{desouza2024heuristic, siu2023smartapps, weisz2024design, cheng2026cua}.
We selected four guidelines relevant to authorization: G1 (making system capabilities and requested permissions clear), G8 (supporting permission denial or withdrawal), G15 (allowing granular control over individual actions), and G17 (providing global permission controls).
Since these guidelines say little about data governance, we adopted three Privacy criteria from \citet{fjeld2020principled}: consent (permission before data is accessed or used), control over the use of data, and ability to restrict processing.

\begin{table*}[t]
    \centering
    \footnotesize
    \setlength{\tabcolsep}{2pt}
    \renewcommand{\arraystretch}{1.05}
    \caption{To systematically evaluate agent authorization, we map high-level AI principles \cite{fjeld2020principled} to operational lenses derived from design guidelines \cite{amershi2019guidelines} and privacy standards.}
    \label{tab:framework_detailed}
    \Description{A two-column table mapping three AI principles to the design guidelines used to evaluate them. The left column names the principle; the right column lists the guidelines it was turned into, each with a one-sentence definition. Transparency maps to one guideline, ``Make clear what the system can do.'' Human Control of Technology maps to three: ``Support efficient dismissal,'' ``Encourage granular feedback,'' and ``Provide global controls.'' Privacy maps to three: consent, control over the use of data, and ability to restrict processing.}

    \begin{tabularx}{\linewidth}{@{}
        >{\hsize=0.46\hsize\linewidth=\hsize\RaggedRight\arraybackslash}X
        >{\hsize=1.54\hsize\linewidth=\hsize\RaggedRight\arraybackslash}X
    @{}}
        \toprule
        \textbf{AI Principles} & \textbf{AI Design Guidelines} \\
        \midrule

        \textbf{Transparency} &
        \textbf{Make clear what the system can do}~\cite{amershi2019guidelines}\newline
        \textit{Help the user understand what the AI system is capable of doing.}
        \\[0.15em]

        \textbf{Human Control of Technology} &
        \textbf{Support efficient dismissal}~\cite{amershi2019guidelines}\newline
        \textit{Make it easy to dismiss or ignore undesired AI system services.}
        \par\vspace{0.15em}
        \textbf{Encourage granular feedback}~\cite{amershi2019guidelines}\newline
        \textit{Enable the user to provide feedback indicating their preferences during regular interaction with the AI system.}
        \par\vspace{0.15em}
        \textbf{Provide global controls}~\cite{amershi2019guidelines}\newline
        \textit{Allow the user to globally customize what the AI system monitors and how it behaves.}
        \\[0.15em]

        \textbf{Privacy} &
        \textbf{Consent}~\cite{fjeld2020principled}\newline
        \textit{The notion that a person's data should not be used without their knowledge and permission.}
        \par\vspace{0.15em}
        \textbf{Control over the use of data}~\cite{fjeld2020principled}\newline
        \textit{The notion that data subjects should have some degree of influence over how and why information about them is used.}
        \par\vspace{0.15em}
        \textbf{Ability to restrict processing}~\cite{fjeld2020principled}\newline
        \textit{The power of data subjects to have their data restricted from use in connection with AI technology.}
        \\
        \bottomrule
    \end{tabularx}
\end{table*}

\subsection{Methods}

\subsubsection{Agent Selection}
We selected agents that are LLM-powered, web-based, and capable of external tool usage and action execution~\cite{feng2025levelsautonomyaiagents, masterman2024landscapeemergingaiagent}. We excluded conversational-only chatbots and focused exclusively on agents' web-based interfaces, rather than the native mobile, desktop, or command-line agents, because these environments involve distinct platform-level permission models. This scope enabled consistent comparison of how agents request and manage access to external services. We employed a multi-stage sampling strategy combining popularity metrics with theoretical sampling~\cite{charmaz2006constructing}. To reflect the market landscape, we began with the Top 50 Gen AI Web Products report~\cite{a16z2025genai}, which yielded 13 agents. We then expanded this list toward data saturation through Google searches (e.g., ``AI agent,'' ``agent,'' and ``LLM agent'') and a review of the literature~\cite{casper2025ai,feng2025regulatory}. The final set of 18 agents spans diverse application domains, including general-purpose assistance (e.g., ChatGPT, Gemini, and Claude), coding (e.g., Replit and Devin), and workflow automation (e.g., Lindy and Gumloop). It also covers different mechanisms for accessing external services, including tool integrations and direct interaction with website interfaces. Rather than seeking statistical generalizability, our sampling aimed to maximize the diversity of authorization patterns. This approach may over-represent specialized agents relative to their market share, but it covers the breadth of emerging designs. Our inclusion criteria are detailed in Appendix~\ref{appendix:inclusion}, and the complete list of agents with their classification is given in Appendix~\ref{appendix:agent-table}.

\subsubsection{Walkthrough Procedure}
We adapted the walkthrough method~\cite{light2018walkthrough}, inspecting the user journey across three stages: entry, everyday use, and exit. Researchers acted as potential end-users using fresh accounts and incognito mode to minimize personalization bias. Our protocol covered: registration and onboarding; navigation of settings and privacy controls; connecting third-party services to observe permission negotiation; using the agent for its intended purpose; testing within and outside permission scope; and disconnecting services. We captured screenshots and field notes at every step, consolidating findings into a detailed document for each agent. For agents offering extensive integrations, we evaluated commonly used services (e.g., email, calendar, drive) across various connection protocols to capture the diverse authorization patterns users encounter. A single agent may exhibit multiple distinct patterns and be categorized under several themes in our findings. The full procedure is detailed in Appendix~\ref{appendix:walkthrough}.

\subsubsection{Analysis}
We adopted an abductive thematic analysis approach~\cite{thompson2022guide}, combining deductive analysis based on the HAI framework in Table~\ref{tab:framework_detailed} with inductive analysis of authorization patterns emerging across agents. The first two authors independently coded a subset of agents, then negotiated discrepancies until consensus was achieved. The first author completed primary coding of remaining agents with regular review sessions to refine the codebook. We classified patterns based on directly observable interface behaviors and, where available, provider-side access dashboards. We use terms such as ``some'' and ``the majority'' together with simple counts to reveal the patterns we observed in our sample, as recommended for qualitative research~\cite{maxwell2010using}. This process identified four themes: a taxonomy of authorization paradigms, and three gaps mapping to the HAI principles of \textit{Transparency}, \textit{Human Control}, and \textit{Privacy}.

\subsection{Landscape Analysis Findings}
\label{sec:study1-findings}

\subsubsection{Two Authorization Paradigms}
Building on \citet{ning2025survey}, we categorize web agents into two modalities that dictate distinct authorization paradigms (Figure~\ref{fig:tool-vs-browser}).\footnote{Some agents, such as Manus, employ a hybrid approach combining both modalities. We detail all agents in the Appendix.}
\textbf{\textit{Tool-Based Agents}} access resources via APIs, mediated by protocols like OAuth~\cite{hardt2012oauth} or MCP~\cite{mcp2024}. While these protocols theoretically support granular scope selection (e.g., ``Read Gmail''), practical implementations lack a shared disclosure standard. Closed ecosystems (e.g., Gemini) enforce consistent but inflexible proprietary structures, whereas open ecosystems suffer from fragmented, third-party-defined interfaces. Consequently, the authorization experience a user encounters depends on the mediating protocol and the specific provider (Section~\ref{sec:transparency}). \textbf{\textit{Web Browsing-Based Agents}} utilize browsing-based interactions~\cite{ning2025survey} and are typically deployed as browser extensions requiring broad environmental permissions (e.g., ``read and change all data on all websites''). While Chrome nominally allows users to restrict extension access to specific sites, for agents with automation capabilities, underlying API permissions (\texttt{tabs}, \texttt{debugger}) can effectively bypass site-specific restrictions~\cite{carlini2012evaluation}, forcing users into a binary choice: grant total browsing access or remove the agent entirely.
Overall, we find that authorization granularity is architecturally constrained by the agent's operational paradigm.

\subsubsection{Transparency: Inconsistent and Inadequate Permission Disclosure}
\label{sec:transparency}

Our analysis reveals recurring transparency failures across the authorization lifecycle, violating the HAI guideline (``Make clear what the system can do'')~\cite{amershi2019guidelines}.

\textbf{(1) \textit{Permission disclosure lacks persistence.}} For the majority of agents (12/18), the specific permission scopes shown during the initial authorization are not retrievable within the agent's UI afterward, forcing users to rely on memory or navigate external platform settings to recall the access rights they granted. ChatGPT exemplifies this pattern: during Gmail connection, Google's OAuth screen displays detailed scopes (``Read, compose, send, and permanently delete all your email from Gmail''), but ChatGPT's settings page shows only ``Gmail -- Connected'' afterward. Browser-embedded agents (e.g., Manus) similarly offload disclosure to \url{chrome://extensions}.

\textbf{(2) \textit{Authorization interfaces are inconsistent across protocols.}} OAuth-based connections (managed by Google, Microsoft) often present standardized, detailed permission screens. However, emerging protocols like MCP present interfaces with inconsistent disclosure standards determined by third-party providers. For instance, Lovable's authorization screen for the Notion MCP requests vague permission to ``Take actions on your behalf,'' hiding the 15+ specific tools (e.g., file system write access) that are only revealed in settings \textit{after} authorization. This \textit{inverse disclosure} pattern forces users to grant access without full awareness of the capabilities being authorized.

\textbf{(3) \textit{Post-authorization disclosure varies widely in quality.}} The vocabulary used to describe permission scope is unstable. Some agents (4/18) expose raw API identifiers or tool names (e.g., \texttt{calendar.acls.readonly}), which are precise but may confuse lay users; others (4/18) offer plain-language summaries and most are too abstract to bound (e.g., ``Search and reference your Notion pages''); half (9/18) provide nothing at all. This variation appears not only across products but even within a single agent (1/18). Users lack a reliable basis for judging what a description actually permits.

\subsubsection{Human Control: Authorization and Revocation Patterns}

We examined how agents implement user controls through authorization (granting permissions) and revocation (terminating permissions), evaluating support for granular, global control and efficient dismissal~\cite{amershi2019guidelines}.

\paragraph{Human Control for Granting Permission}
Our analysis reveals a disconnect between system-level authorization (protocol-defined access) and interaction-level controls (UI-based behavioral constraints). While system-level permissions remain broadly bundled, agents increasingly rely on interface controls to simulate granularity.

\textbf{System-Level Controls.} At the protocol layer, we identified three patterns. \textbf{(1) \textit{Bundled authorization}} represents the dominant paradigm: all agents (18/18) employ bundled permissions for at least some integrations, forcing users to accept indivisible permission groups. For instance, Gemini bundles all Google Workspace access, and many MCP-based integrations offer zero disaggregation. \textbf{(2) \textit{Selective authorization}} offers granular control during authorization through checkboxes or scope selectors, but appears only for specific service providers and in some agents (7/18). Lindy offers the most sophisticated version, dynamically requesting specific permissions only when actions are added to a workflow. Browser-based agents employ \textbf{(3) \textit{Universal Access}} (3/18), demanding blanket permissions to ``read and change all data'' across the web, a zero-granularity model without meaningful boundaries.

\textbf{Interaction-Level Controls.} To compensate for broad system-level access, agents introduce interface-layer guardrails that constrain behavior without modifying the underlying tokens. \textbf{(1) \textit{Work\-flow-based controls}} (2/18) allow users to design conditional logic flows specifying when and how agents act. \textbf{(2) \textit{Tool-level permissions}} (2/18) enable setting individual tools to ``Always Allow,'' ``Never Allow,'' or ``Ask Each Time,'' allowing users to separate read and write permissions within the same connection. \textbf{(3) \textit{Adjustable autonomy}} (2/18) offers levels from Low (human reviews every action) to Max (independent execution), or a confirmation mode that users switch on. \textbf{(4) \textit{Contextual checkpoints}} are initiated by the agent rather than set by the user: the agent decides when to pause and request approval (e.g., ``I want to confirm before proceeding''), so users cannot anticipate when these occur. Most agents (12/18) offered only this control. We also observed cases where agents executed actions autonomously without any request for approval.

\paragraph{Human Control for Revocation}
Whether access truly ends after disconnection is not something a user---or we---can establish from outside these systems. We relied on the only external evidence available: where providers offered a third-party access dashboard, we compared its records against the agent's claims. Four patterns emerged. Among the 13 agents whose grants were externally checkable, we observed \textbf{(1) \textit{Genuine Revocation}} (6/13): disconnecting through the agent UI removes the grant from the provider's dashboard, and reconnecting requires a fresh consent screen. \textbf{(2) \textit{Lazy Disconnect}} (7/13) leaves the two sides in disagreement: users click ``Disconnect'' and receive confirmation, yet the provider's dashboard continued to list the grant afterward. In one case (Fig.~\ref{fig:lazy-disconnect}), reconnecting produced no consent screen and reported that the agent ``already has some access'' to twelve services. In addition, we observed two patterns in which the agent's own interface offered no way to disconnect a service. \textbf{(3) \textit{No Exit}} (1/18) provides no UI mechanism to revoke authorization once granted: after a service is connected through a file picker, users cannot disconnect it without navigating to external OAuth management. \textbf{(4) \textit{All-or-Nothing Removal}} (1/18) forces complete application uninstallation as the only revocation path. One browser-extension agent's floating window cannot be restricted or disabled; users must uninstall the entire extension to terminate its access to email content and browsing behavior.

\subsubsection{Privacy Risk}
Because authorization grants agents deep access to sensitive personal contexts (e.g., emails), understanding data destination is critical. However, we identified a pervasive \textbf{\textit{Default Opt-In}} pattern: about half of the agents (9/18) automatically enroll users' data for model training or evaluation. Most of the others (8/18) offer no data-use setting that we could find in their interfaces. Only one agent (1/18) defaults to opt-out. This risk is particularly acute for wrapper applications, where it remains unclear whether user data is passed to underlying LLM providers for training. Furthermore, opt-out mechanisms are sometimes paywalled or obscured deep within nested settings. Consequently, users grant access for immediate task completion but inadvertently consent to indefinite retention and opaque downstream training.

\paragraph{Summary} Viewed through our HAI lens, the landscape shows three characteristics.
\textbf{(1) \textit{An evolving, inconsistent market falls short on transparency.}} Authorization design varies across protocols, products, and even connectors within one product. Many scope descriptions are vague or unavailable after authorization, making it difficult for users to understand what access they are granting or review what they have already granted. \textbf{(2) \textit{Control shifts from deterministic enforcement to model compliance.}} Most agents follow a two-layer architecture, placing interaction-level controls on top of a protocol-level grant. At the protocol level, however, bundled authorization is the most common pattern, so users often cannot choose granular settings and must rely on controls during interaction. These controls are probabilistic rather than enforced, and their design is left to each company; many products give users few ways to configure them. Whether an agent acts safely therefore depends largely, and opaquely, on the model's alignment. \textbf{(3) \textit{Opaque data use.}} Connecting an agent gives it access to large amounts of personal data, yet data use often defaults to opt-in and the opt-out is hard to find. Data use is even less transparent in wrapper applications, where it is unclear whether user data reaches the underlying model provider.

\section{User Study: User Perceptions of Authorization Patterns}
\label{sec:study2-method}
The landscape analysis addressed RQ1 and identified recurring patterns that limit user understanding and control. Building on these findings, we conducted remote interviews and co-design sessions with 14 participants between May and July 2026. The study examined how users reason about and manage agent authorization (RQ2) and their expectations and design needs for maintaining control over agent authorization across its lifecycle (RQ3).

\subsection{Participants}
We recruited fourteen participants through purposive sampling \cite{palinkas2015purposeful} via open calls on social media and the authors' professional networks. To avoid priming participants, the recruitment advertisement broadly described the study as exploring ``how people interact with AI assistants and AI agents,'' without mentioning specific authorization problems. Eligibility required participants to be at least 18 years old, to have used an AI assistant or agent at least weekly to ensure familiarity with such systems, and to have tried an AI agent or agentic feature at least once.

We sought variation in technical background and agent-use experience to capture a range of perspectives rather than compare these groups. Our sample included technical and non-technical participants, ranging from users who delegated tasks across multiple connected services to primarily conversational users beginning to explore agentic workflows. Table~\ref{tab:demographics} summarizes participant demographics and AI use. Thirteen participants had used at least one of the agents examined in Study~1 (ChatGPT, Claude, or Gemini); the remaining participant used other AI products such as Cursor. Each participant completed one approximately 70-minute remote Zoom session and was compensated at a rate of 20 USD per hour.

\begin{table*}[t]
    \centering
    \footnotesize
    \setlength{\tabcolsep}{3.5pt}
    \renewcommand{\arraystretch}{1.05}
    \caption{Participant demographics and AI use.
    \textsuperscript{T} indicates a technical background in computer science or software engineering.
    AI use reports general-use frequency and agent experience:
    H = heavy (daily autonomous use, multiple connected services, or custom workflows);
    M = moderate (regular supervised agent use or 1--2 connected services);
    E = exploring (primarily chat-based use while exploring agentic workflows). AI Products Used: products participants reported using.}
    \label{tab:demographics}
    \Description{A table of the 14 interview participants, one row per participant, with seven columns. The columns are participant identifier P1 to P14, gender, age range, academic or professional background, AI use, AI products used, and main use cases. A superscript T after the background marks the six participants with a technical background in computer science or software engineering. All ages fall in the 18 to 24 or the 25 to 34 range. The AI use column gives how often the participant uses AI, twelve daily and two weekly, followed by a letter for depth of agent use: heavy (P2, P6, P11, P12, P14), moderate (P1, P5, P8, P9, P13), or exploring (P3, P4, P7, P10). Backgrounds include software engineering, computer science, economics, management, sociology, marketing, game design, biology, law, and finance.}
    \begin{tabularx}{\linewidth}{
        @{}
        l
        l
        l
        >{\raggedright\arraybackslash}p{2.55cm}
        l
        >{\raggedright\arraybackslash}p{3.7cm}
        >{\raggedright\arraybackslash}X
        @{}
    }
        \toprule
        \textbf{ID} &
        \textbf{Gender} &
        \textbf{Age} &
        \textbf{Background} &
        \textbf{AI Use} &
        \textbf{AI Products Used} &
        \textbf{Use Cases} \\
        \midrule

        P1 & Woman & 18--24 & Software engineering\textsuperscript{T}
            & Daily (M) & ChatGPT, Claude & Translation, search, brainstorming, coding, presentations, email \\

        P2 & Man & 25--34 & Software engineering\textsuperscript{T}
            & Daily (H) & ChatGPT, Gemini, Claude, OpenClaw & Coding, search, text editing, workflow integration \\

        P3 & Woman & 18--24 & Economics
            & Weekly (E) & ChatGPT, Claude, Gemini & Search, daily-life advice, health, writing, fact-checking \\

        P4 & Woman & 25--34 & Management
            & Daily (E) & ChatGPT, NotebookLM & Search, daily-life advice, product recommendations \\

        P5 & Woman & 18--24 & Computer science\textsuperscript{T}
            & Weekly (M) & ChatGPT, Claude, Gemini & Coding, server management, file operations \\

        P6 & Man & 25--34 & Software engineering\textsuperscript{T}
            & Daily (H) & Claude, OpenClaw & Coding, software testing, research, email \\

        P7 & Woman & 25--34 & Sociology
            & Daily (E) & ChatGPT, Claude & Study assistance, data analysis, note-taking, literature review \\

        P8 & Woman & 25--34 & Marketing
            & Daily (M) & ChatGPT, Claude & Search, writing, data analysis, email, notes \\

        P9 & Woman & 25--34 & Game design
            & Daily (M) & ChatGPT, Claude, Gemini & Design, search, presentations, email management \\

        P10 & Man & 18--24 & Biology
            & Daily (E) & ChatGPT, Cursor & Coding, brainstorming, search, debugging \\

        P11 & Man & 18--24 & Computer science\textsuperscript{T}
            & Daily (H) & ChatGPT, Claude, Gemini, internal company agent & Coding, project planning, scheduling \\

        P12 & Man & 25--34 & Computer science\textsuperscript{T}
            & Daily (H) & ChatGPT, Claude & Research, programming, academic writing, email, file management \\

        P13 & Woman & 25--34 & Law
            & Daily (M) & ChatGPT, Claude & Casual chat, literature search, academic writing, coding, email \\

        P14 & Man & 25--34 & Finance
            & Daily (H) & Cursor, WorkBuddy & Data monitoring, financial analysis, search, report generation \\

        \bottomrule
    \end{tabularx}
\end{table*}

\subsection{Study Design and Procedure}
Each remote session proceeded in three main phases: a semi-structured interview (15 min), a scenario-based interview (35 min), and a generative co-design activity (20 min).

\subsubsection{Semi-Structured Interview}
We began with a semi-structured interview about participants' prior use of AI assistants and agents and their experiences with permission and access decisions. We asked participants to describe how they used agentic features, how they interpreted and responded to permission requests, and any strategies they used to manage agent access. This phase elicited participants' existing practices and concerns before they encountered the study-provided authorization scenarios and design alternatives.

\subsubsection{Scenario-Based Interview}
Participants then examined six scenarios derived from our landscape analysis~\cite{sampson2020turning}. To support ecological validity, each scenario presented one to three mock-up interfaces that reproduced authorization designs observed in commercial agents, with product names replaced by a generic agent. We situated most scenarios in email, a context familiar to participants with varying technical backgrounds~\cite{dabbish2005understanding} in which actions have tangible consequences that are relatable to participants~\cite{robertson2021can}. Keeping one domain also made the lifecycle continuous across scenarios, and the interview discussion centered on the authorization patterns rather than on the specific email task. Scenarios 1--5 followed the authorization lifecycle (Connect $\rightarrow$ Set Permissions $\rightarrow$ Use $\rightarrow$ Review $\rightarrow$ Revoke), mirroring how users encounter authorization in practice and mapping onto the subsequent co-design activity. Scenario 6 examined opaque data use, a cross-cutting concern amplified by agents' access.
Details of how each scenario maps to the landscape findings are provided in Appendix~\ref{appendix:mapping}, and the interfaces are shown in Appendix~\ref{appendix:interfaces}.

We used the scenarios as interview vignettes to elicit situated reflections rather than evaluate the mock-ups themselves~\cite{sampson2020turning}. To capture participants' initial interpretations before inviting comparison, we presented interfaces sequentially, one at a time. The lifecycle order remained fixed, while the order of interface variants within each scenario was randomized. For each scenario, participants first thought aloud~\cite{ericsson1993protocol} about what they noticed and whether they would proceed. The interviewer then probed their mental models of permission scope and agent autonomy and asked them to relate the scenario to prior experiences. For example, we asked whether they had encountered similar designs and how they had responded. Participants' accounts therefore often extended beyond the interfaces shown. Where a scenario included a second interface, participants viewed it only after fully discussing the first, which preserved their initial responses and minimized cues about a preferred option~\cite{dell2012yours}.

\subsubsection{Co-Design Activity}
\label{sec:codesign-materials}
Following the walkthroughs, participants engaged in a co-design activity structured around the authorization lifecycle. This activity served as a generative probe~\cite{sanders2012convivial} to elicit participants' ideal authorization experiences, surfacing latent preferences about how much control they want and at what moments. We provided 15 design hint cards plus one blank card (Appendix~\ref{appendix:codesign}). Each card presented a single design concept (e.g., ``auto-expiration of permissions,'' ``activity log of agent actions'') informed by prior usable privacy research. For instance, the activity log card drew on work showing that quantified access data prompts privacy reassessment~\cite{almuhimedi2015location}. Cards were offered as optional inspiration; participants could combine ideas, ignore them entirely, or propose new concepts. Figure~\ref{fig:codesign-example} in Appendix~\ref{appendix:codesign} shows one participant's completed board. We concluded by asking which single change they valued most and who should be responsible for making authorization clear.

\subsection{Data Collection and Analysis}
With participant consent, we recorded all fourteen sessions, totaling 16.6 hours (mean = 71 minutes), and transcribed them verbatim. We also collected screenshots and artifacts from the shared Figma boards, including selected hint cards, lifecycle arrangements, and participant-generated concepts.

We analyzed the transcripts and screenshots using codebook thematic analysis~\cite{macqueen1998codebook,saldana2009coding}. Two researchers independently open-coded a subset of transcripts and met weekly to consolidate overlapping codes, clarify definitions, and develop a shared codebook. We then applied the codebook to the remaining transcripts while reviewing the Figma artifacts to connect participants' accounts with their co-design outputs. The codebook was revised iteratively, and disagreements were resolved through discussion rather than inter-rater reliability, consistent with qualitative HCI practice~\cite{mcdonald2019reliability}. Finally, we grouped the codes into higher-level themes aligned with our research questions.

\subsection{Ethics}

This study was approved by our institutional review board (IRB). All participants completed a consent form before the session. All data were anonymized at transcription with pseudonymous codes (P1--P14). Audio recordings were stored securely and accessible only to the research team. Participants were informed that some scenarios might surface concerns about tools they currently use, and were reminded they could skip any scenario or stop at any point.

\section{User Study Findings}
\label{sec:findings}
This section presents our findings for RQ2 and RQ3. Sections~\ref{sec:f-factors}--\ref{sec:f-strategies} examine what participants considered when granting permissions, the concerns and challenges they raised, and how they managed agent authorization (RQ2). Section~\ref{sec:f-designs} presents participants' expectations for agent authorization and the designs participants proposed to support authorization control (RQ3).

\subsection{Factors Shaping How Users Define Authorization Boundaries}
\label{sec:f-factors}
Participants did not apply a single, stable policy when deciding what to authorize. We identified several factors that shaped their decisions. Across these factors, participants evaluated both \textit{action scope} (what an agent could do) and \textit{resource scope} (which accounts and data it could reach).

\subsubsection{Perceived Benefit.}
Participants tended to grant broader access when they perceived greater benefits from using the agent (11/14).
Participants described two types of benefit: improving efficiency in existing tasks and augmenting their capabilities. For example, P14, who works in finance and had no technical background, said that scraping announcements from websites used to be \textit{``really hard,''} but \textit{``with an agent, you just tell it directly.''}
Many participants were willing to accept privacy risks in exchange for these benefits (9/14). As P8 said, \textit{``If this agent fits my purpose, then I'm willing to compromise on my privacy.''}
Conversely, participants refused access when the benefit was small. P11 rejected a bundled email MCP because it offered \textit{``limited value but relatively high risk,''} yet was willing to accept the same level of access to team documents that he needed for work.

\subsubsection{Provider Reputation.}
Some participants considered the agent's provider when deciding whether to grant access (6/14). They were more willing to grant access to agents from large or familiar companies than to those from unknown developers.
P6 explained that he would not use an agent from \textit{``some unknown small operation,''} but he would trust one from Google because if there is an issue, \textit{``there are a lot of people who'll help me sue them.''}
Similarly, P9 would install a browser extension only from an AI product that she already used.
P5 connected Gmail and Google Docs only to Gemini because, in her view, \textit{``whether I connect it or not they'll have the data anyway.''}
However, P8 said that she \textit{``wouldn't trust any AI company''} regardless of who developed the product.

\subsubsection{Reversibility and Recoverability.}
Participants were reluctant to authorize actions that could not be undone (9/14).
Even within the same service, participants were more willing to authorize reversible actions than irreversible ones.
For example, P2 allowed an email agent to create drafts and archive messages without asking because these operations are reversible, but he wanted it to ask each time before sending or deleting an email.
Similarly, P5 was comfortable letting an agent create files in her own space because she could \textit{``see it and then undo it,''} whereas with a sent email, \textit{``you can't take that back.''}
Participants also considered whether they had the skills and tools to recover from mistakes.
P8 worried that if an agent \textit{``breaks something,''} she \textit{``wouldn't be able to fix it.''}
In contrast, P6 let a coding agent act freely because his repository \textit{``frequently saves revision history.''}

\subsubsection{Effort of Verification and Oversight.}
Participants also considered how much effort it would take to oversee what an agent did with the access they granted (11/14).
They preferred to delegate actions whose outcomes they could easily verify.
P2 explained that he used agents where he \textit{``already know[s] what the result will be.''}
When verifying an action required as much effort as performing it, participants saw little reason to authorize it. After an agent drafted an email with a time-zone error, P8 felt that \textit{``if I'm going to check it anyway, I might as well just do it myself.''}
Notably, the effort of oversight sometimes led participants to grant broader access. P9 gave an agent permission to read all of her files because she could not \textit{``sit there clicking for 30 minutes straight''} to approve each request.

\subsubsection{Acting on the User's Behalf and Third Parties.}
Participants were cautious about authorizing agents to interact with third parties on their behalf (9/14). P11 described an agent that communicates in his name as \textit{``essentially representing me,''} so that any inappropriate wording would be \textit{``ultimately coming out of my mouth.''}
Such actions could create commitments or impressions that participants did not intend. P3 did not want an agent to send a message that confirmed her attendance at a meeting, asking, \textit{``what if I don't want to go?''} and P10 expected that people who knew a response was automated \textit{``probably won't want to communicate this way anymore.''}
Beyond communication, participants set stricter boundaries whenever an agent's actions or data access involved third parties (11/14). P9's \textit{``main standard is whether it involves interaction with other people,''} and P13 withheld access to her contact list because it contained other people's information.
An exception was simple acknowledgements such as \textit{``received,''} which some participants were willing to delegate (P10, P13).

\subsubsection{Data Sensitivity.}
Participants' authorization decisions also depended on the sensitivity of the data an agent could access (11/14). They generally assessed sensitivity based on the harm that exposure could cause. Participants were particularly protective of payment information, Social Security numbers, passwords, and confidential company data. For example, P8's biggest concern was that an agent with access to her saved credit cards \textit{``might spend money randomly,''}
and P14 would \textit{``absolutely never''} give an agent his company's fund holding data because a leak \textit{``would have a huge impact.''}
In contrast, most participants were not concerned about information such as their names, addresses, or phone numbers (11/14). P12 considered this information \textit{``already out there.''}
Some participants were also protective of their own ideas and unpublished work (6/14). P9, for instance, did not want \textit{``other people directly using my intellectual output.''}

\subsubsection{Task Setting.}
Participants made different decisions about the same action depending on the setting in which the agent would be used (11/14). P14 connected an agent to his workplace messaging tool, where he had \textit{``only added work colleagues,''} but never to his personal messaging app. Similarly, P13 was comfortable giving an agent access to her work email but not to her personal email, which contained \textit{``private conversations.''} However, participants were not always more willing to grant access in work settings. P14 would be concerned about running a browser agent on his work computer, because \textit{``if certain work stuff gets leaked, your entire career is done.''} The setting therefore mattered because it changed who might be affected, what data the agent could access, and how useful the agent would be.

\subsection{Users' Concerns and Challenges in Authorizing Agents}
\label{sec:f-barriers}
This section summarizes participants' concerns about granting access to agents and the difficulties they faced when trying to manage that access.

\subsubsection{Concerns About Granting Access to Agents.}
Participants raised a range of concerns about granting access to agents. Some, such as data leakage and excessively broad access, are shared with mobile and web applications. Others concerned the consequences of an agent's autonomy, including unintended or unnoticed actions, misrepresentation of users, and safeguards controlled by the agents themselves.

\paragraph{\textbf{Unintended and unseen actions (13/14).}} The most common concern was that an agent would act in ways participants had not asked for or were not aware of. P13 worried that an agent might be \textit{``taking actions even when I don't need it to,''} and P14 was \textit{``especially afraid it might go crazy and send weird stuff to all my contacts.''} P8 had experienced this herself. After she connected Notion, the agent \textit{``randomly connected to Notion and started writing things,''} although her \textit{``query itself had absolutely nothing to do with Notion.''} Participants were also concerned that they would not notice such actions. P4 was afraid of \textit{``not knowing what it actually did---not knowing the consequences, not knowing the process,''} and P13 noted that \textit{``at night when I'm sleeping, it might be doing things.''} These concerns were most serious when the result could not be undone, such as deleted or overwritten files (8/14).

\paragraph{\textbf{Misrepresentation (11/14).}} Participants were concerned that an agent acting on their behalf could misrepresent them to other people, even when they had asked it to act. P9 explained that an agent \textit{``doesn't know what I've been doing, so there's no way it can accurately reply or respond to others on my behalf.''}

\paragraph{\textbf{Safeguards that depend on the model (8/14).}} Participants were concerned that the checks meant to protect them were controlled by the agent itself. P2 pointed out that if the model does not display an approval request, \textit{``the email will get sent.''} P11 explained that this control \textit{``isn't in my hands---it's on the model's side,''} and that the model \textit{``might not always do it well.''} P8 added that if a company changed \textit{``the asking threshold''} of its model, \textit{``you have no way of knowing.''} For the same reason, some participants did not want the agent to judge which actions were risky. As P14 said, \textit{``We can't let the agent decide on its own.''}

\paragraph{\textbf{Excessive and persistent access (13/14).}} Participants were also uncomfortable when an agent could reach more data and resources than a task required. P2 noted that a browser agent requested permissions that were \textit{``much more than what they need.''} Many were concerned that this access could remain after they believed it had ended (11/14). P11 observed that with permissions granted for a single task, \textit{``you planned to revoke them afterward, but over time you just forgot.''}

\paragraph{\textbf{Data exposure (9/14).}} Participants were concerned that private or confidential data within an agent's reach could be leaked. This concern extended to how the provider itself might use their data. Most participants preferred that their data not be used to train models, and some were concerned that their intellectual property, such as ideas or unpublished work, could be leaked through training (6/14). However, some of them considered their data neither sensitive nor valuable and were less concerned about such use (5/14).

\paragraph{\textbf{External threats (3/14).}} Only a few participants mentioned threats from outside parties. P6 imagined a case in which \textit{``a hacker compromised your account,''} and P1 raised the possibility that an AI could be \textit{``hacked by others.''} Their concern was about what a compromised agent could do with the access it already held.

\subsubsection{Challenges in Managing Agents' Access.}
Participants also faced challenges in understanding and managing an agent's access in practice. These challenges stemmed partly from the design of authorization interfaces (e.g., unclear descriptions and buried settings) and partly from agents' autonomous and dynamic nature. The former also aggravated the latter, since unclear interfaces made agents' actions harder to follow.

\paragraph{\textbf{Ambiguous permission boundaries (14/14).}} All participants struggled to determine what a permission allowed, when it applied, or how long it lasted. Technical identifiers excluded non-specialists, while broad natural-language descriptions were readable but underspecified. P4 explained that \textit{``to what extent specifically, I don't know,''} and P1 noted that a phrase such as \textit{``take actions''} could encompass almost anything. Participants were also uncertain whether a grant covered one action, one session, or future use, and whether access ended after disconnection.

\paragraph{\textbf{Limited visibility into agent behavior (12/14).}} Most participants could not determine how an agent used its permissions, even when they understood the stated scope. P3 rejected browser access because \textit{``I don't know what data it's actually looking at, what it's taken.''} Runtime checkpoints showed individual actions but did not reveal whether the agent acted without triggering one. As P4 said, \textit{``The fact that it asks me does give me some peace of mind, but I don't know whether it's doing things without asking me when it doesn't ask.''} Participants also could not predict when an agent would ask for confirmation. P6 did not know \textit{``what it considers an `important checkpoint.'\,''}

\paragraph{\textbf{Oversight did not scale (6/14).}} Some participants found that the volume and pace of agent activity and output exceeded their capacity for review. P11 used a coding agent at work to handle large projects and found it hard to monitor the agent's behavior, noting that he \textit{``simply cannot manually look at every single piece.''} P8 added that errors could go unnoticed even in simple tasks based on real-world experience, such as sending the wrong meeting time in an email written by an agent.

\paragraph{\textbf{Permission fatigue (9/14).}} Most participants admitted to approving permission requests without reading them. P1 noted, \textit{``I don't pay much attention \ldots{} I just approved that,''} and P3 assumed that \textit{``If I don't select it, then it probably can't function properly.''} Repeated prompts had the same effect. P11 described how, on a long task, \textit{``you run for a minute, a popup appears \ldots{} then after another 30 minutes another popup comes up,''} so that \textit{``the end result might be that I still end up turning everything on.''}

\paragraph{\textbf{Obstructive defaults and forced consent (10/14).}} Participants objected to data collection that was enabled by default and to permissions that could not be refused. P4 discovered that training was enabled without realizing that it was optional (\textit{``I didn't even know I could choose whether to allow it or not''}), and P5 said of a permission request, \textit{``I can't refuse. If I want to use it, I can only accept.''} Protective controls were also difficult to find. P2 recalled a service that required users to \textit{``actually send them email to opt out,''} and P14 had not reviewed the permissions of a workplace tool because \textit{``I couldn't find where it was.''}

\paragraph{\textbf{Lack of technical expertise (10/14).}} Most participants could use agents effectively without the technical knowledge needed to understand how their access worked. P14 observed that people \textit{``only know how to use these things but don't know how to manage them.''} Participants also applied assumptions from familiar technologies. P7 interpreted \textit{``based on your access level''} as limiting the agent, when it meant that the agent inherited their account privileges. Even participants with technical backgrounds could not say what a particular agent accessed, retained, or transmitted.

\subsection{How Users Manage Agent Authorization in Practice}
\label{sec:f-strategies}

When existing permission controls did not support the boundaries participants wanted, they adjusted how they used agents. We identified four practices.

\subsubsection{Checking Outputs Rather Than Process.}
Most participants (13/14) oversaw agents by reviewing task outputs rather than approving each step. Once they granted access for a task, they allowed the agent to proceed without further intervention.
P5 explained that \textit{``whether it's good or not I can directly tell from the results,''} so \textit{``as long as they look fine on the surface, I just let it run.''}
However, participants reserved step-by-step approval for actions that were irreversible or that involved other people.

\subsubsection{Constraining Delegation and Exposure.}

All participants (14/14) limited agents' practical authority by retaining consequential tasks and delegating routine work. P14, for example, would automate tasks involving \textit{``mechanically clicking through stuff.''} Most participants (13/14) also minimized the resources they connected; as P8 put it, \textit{``If I don't think I'll need something, I won't turn it on.''} When interfaces lacked suitable controls, participants created their own boundaries.
P10 used only an agent's read function \textit{``because I know it won't change anything.''} P5 did not allow the agent to delete files. Instead, she asked the agent to put things to be deleted in a folder, \textit{``and then I go delete them myself.''}
P2 withheld API keys and ran agents on a separate server, while P14 anonymized financial data before using an agent.

\subsubsection{Calibrating Access Over Time.}

Half of the participants (7/14) began with limited access and expanded it after an agent behaved predictably, often allowing read access before writing or external action. P9 explained: \textit{``At the beginning I wouldn't grant full permission, and it would stop and ask me. Then after it asks me a few questions, I realize, oh, this isn't anything critical, and then I'd just give it permission to handle everything.''} Experience did not remove every boundary: most participants (10/14) continued to withhold permissions for deletion and outbound communication.

\subsubsection{Accepting Access as a Practical Compromise.}

All participants continued using agents despite unresolved concerns. They accepted access when refusing it would impair a useful feature or when no comparable alternative was available. P7 said that she would keep using a product even after a failed revocation, because there were few good alternatives: \textit{``It's like I have no other choice.''} Payment changed this calculation for a few participants (3/14). P14 tolerated data use in exchange for a free service but not if he had paid.

\subsection{Users' Expectations and Design Needs for Agent Authorization}
\label{sec:f-designs}

This section presents participants' expectations for agent authorization and the designs they developed during the co-design activity.

\subsubsection{Expectations for Agent Authorization.}
Throughout the interview, participants described what they expected from authorization when an agent acts on their behalf. We identified four expectations.

\paragraph{\textbf{Granting a permission should not authorize every action it enables.}}
Most participants (13/14) distinguished between granting a permission and approving each use of that permission. P3 said that she might allow an agent to use the email-sending feature, \textit{``but that doesn't mean I agree for it to send this particular one out.''}
For consequential actions, participants expected to approve each use based on its specific context, including the content of the action and whom it would affect, and they did not want this approval to extend to later uses.
P8 expected an agent to confirm \textit{``anything it's actually going to execute,''} and P11 objected that an agent \textit{``might do things across many different MCPs,''} yet \textit{``it just asks you, `Can I start this?'\,''}

\paragraph{\textbf{Agents should be bound by enforcement within user-defined limits.}} Participants expected the limits that they set to be enforced deterministically. P11 described a permission set in advance as one over which \textit{``I have a definitive say---if I say no, it absolutely cannot have that access,''} and P5 would \textit{``rather it be hard-coded than something based on a prompt.''}
Participants also expected to define risky actions based on their own preferences. As P13 explained, \textit{``the files [the agent] considers risky, I might not consider risky.''}

\paragraph{\textbf{Access and actions should be limited to the delegated task.}} Participants expected an agent to access only what a task required and to act only on what they had asked. P12 said that an agent \textit{``should only really access the files that I ask it to or which are relevant,''} and P1 trusted a browser agent with broad access because \textit{``it will only do things if I ask it to.''} Participants likewise expected access to end once they disconnected a service. When a scenario showed access remaining after disconnection, P11 called the revocation \textit{``fake,''} and P8 considered it \textit{``bordering on deception.''}

\paragraph{\textbf{Agents' access and actions should be transparent and open to inspection.}} Participants expected transparency about what an agent was able to access and what it had done. P4 wanted to \textit{``clearly know what it can actually do and what it can't do,''} and P5 stated, \textit{``I really need that transparency. Otherwise I don't know what it's doing.''}
However, participants did not necessarily want to monitor agents continuously but expected to be able to review their actions when needed.
As P7 explained, \textit{``if I suddenly want to check what's been done behind my back, I'd want there to be a log.''}

\subsubsection{Design Ideas and Preferences.}
In the co-design activity, participants turned these expectations into concrete designs. They did not simply reuse the hint cards. Each board contained between 2 and 11 of the 15 cards (median 7), and 11 participants proposed ideas that were not on any card. We summarize five design needs below.

\paragraph{\textbf{Selective and legible permissions at setup.}}
At the system level, participants wanted to understand each choice and selectively grant permissions when connecting a service. The most adopted design was a checklist in which each permission can be turned on or off individually (11/14),
and separating read access from actions that modify data or affect others was the most common scoping request (14/14). To make these choices understandable, participants wanted brief summaries with details available on demand (13/14) and descriptions that name actions rather than expose tool or API terminology (10/14). They were also aware that detailed choices take effort, and suggested presets and batch settings with per-item overrides to keep them manageable (12/14). P11 further suggested that an agent tell users which services they need to complete the current task.

\paragraph{\textbf{Layered control across setup and use.}} Participants treated system-level permissions and interaction-level controls as complementary layers of authorization (11/14). Permissions set at setup defined the outer boundary of an agent's access, while interaction-level controls addressed particular uses within that boundary. For this second layer, participants widely requested rules that stay in effect for each type of action and can be set to always allow, ask each time, or never allow (13/14). P2 described how he would apply them: \textit{``If we send, then ask each time. But for search, create draft, or read inbox, I will just always [allow].''} In contrast, participants found it difficult to interpret a single autonomy setting that ranges from low to high and determines how often the agent asks (10/14), and few placed it on their boards (2/14). As P1 asked, \textit{``What does medium mean?''} Participants also wanted the two layers to remain consistent. P10 proposed that a tool turned off at setup should appear as disabled during use. A few participants (P1, P4, P14) considered interaction-level rules unnecessary once they had set detailed permissions at setup.

\paragraph{\textbf{Confirmation with action preview.}}
Most participants adopted a design in which the agent pauses for a few seconds before a risky action so that the user can confirm or cancel it (9/14), but several questioned its countdown timer (P1, P2, P10, P13, P14). The delay mattered less to them than the information. As P4 said of an approval request without content, \textit{``I didn't even know what it had written.''}

\paragraph{\textbf{Review and expiry on the user's terms.}} Participants wanted to stay informed about an agent's activity without being required to monitor it. A persistent record of what an agent had accessed and done was widely requested (11/14), yet many participants expected that they would not open it without being reminded (7/14). As P14 admitted, \textit{``it's really hard for me to proactively go look for this stuff.''} They therefore proposed periodic summaries of notable activity. Automatic expiry received less support. While some participants wanted access to end after a task, session, or project (6/14), few adopted a design where permissions expire automatically after a set time (4/14). Participants worried they might forget that access had expired or preferred to decide for themselves when it should end.

\paragraph{\textbf{Verifiable revocation, separate from data deletion.}} Participants wanted evidence that access had ended and a separate choice about data that had already been collected (10/14). Four participants (P1, P3, P8, P10) combined two cards into one flow, in which they first chose which collected data to delete and then received a receipt confirming that access had been removed. Some also questioned whether an agent's own confirmation was sufficient. P2 and P14 expected it to come from the service provider, which P2 described as \textit{``the source of your data.''}

\section{Discussion}

\subsection{From Permission Grants to Continuous Agent Delegation}
\label{sec:dis1}
Permission systems have long made it difficult for users to understand technical scopes and remain attentive to repeated requests~\cite{felt2012android,felt2012ask,vance2017we}. Our studies suggest that autonomous agents inherit these usable-security problems, compound them, and introduce new ones.

\paragraph{\textbf{Usable-security problems that extend to agents.}} Combining the two studies, we found that long-standing usable-security problems carry over to agent authorization in two major aspects. (1) \textit{Problematic designs persist in agent products.} Our landscape analysis found that many commercial agents lacked transparency and granular control, and that their data-use practices were often opaque. Participants in the user study struggled with these designs. These findings align with the over-privilege and dark patterns documented for mobile apps, websites, and consent interfaces~\cite{felt2011android,gray2021dark,mathur2021makes,tran2025dark}. (2) \textit{Fatigue and resignation remain.} Although participants voiced concerns about broad access and data use, many described accepting access because repeated requests were tiring or refusing meant losing the service. This corroborates prior work on habituation, privacy fatigue, and digital resignation~\cite{vance2017we,choi2018role,habib2022okay,draper2019corporate}.

\paragraph{\textbf{Problems that agents amplify or introduce.}} Our studies further show that the dynamic and autonomous nature of agents amplifies some of these problems and introduces new ones. A conventional application uses its permissions for functions that developers have defined in advance. An agent, in contrast, determines during execution which actions to take and when to perform them. We identify three consequences: (1) \textit{The dynamic nature of agents makes broad access a structural tendency.} Prior work attributed over-privilege largely to developer error~\cite{felt2011android}. For agents, the access that a task requires cannot be fully specified in advance, which creates a trilemma. Narrow permissions risk task failure, broad permissions violate least privilege~\cite{saltzer1975protection}, and frequent requests induce fatigue~\cite{felt2012android}. Our user study also shows that some participants granted broad access to avoid repeated approvals. (2) \textit{Safeguards shift from deterministic enforcement to probabilistic model behavior.} Our landscape analysis shows that many agents depend on the model's own judgment of when to request approval, while current models do not perform reliably~\cite{liu2026agentabstain}. This leaves a gap between the deterministic enforcement that users expect and the model-dependent safeguards that agents provide. (3) \textit{Agent autonomy introduces concerns about actions taken on users' behalf.} Participants were concerned about unrequested or unobserved actions, irreversible damage, and misrepresentation to others, and their capacity to oversee how an agent used its access did not scale with its autonomy~\cite{sterz2024oversight,dhanorkar2026oversight}. Notably, no participant raised prompt injection unprompted, despite its prominence in agent security research~\cite{greshake2023not,debenedetti2024agentdojo}. This indicates that the ordinary behavior of agents raises concern even in the absence of an adversary.

We also found that participants' permission decisions were highly contextualized and depended on multiple factors, which aligns with prior work~\cite{nissenbaum2004privacy,wijesekera2017feasibility,wu2026automating}. Notably, most participants distinguished granting a permission from approving a specific action. They granted a technical capability while expecting its exercise to remain bounded by the purpose, context, and consequences of their delegation. This difference between technically granted access and contextually delegated authority extends prior findings from data access to agent actions and distinguishes agent authorization from app permissions. Together, these findings show that agent authorization extends beyond a one-time permission decision to an ongoing human--agent interaction.

\subsection{Design Implications for Agent Authorization}
\label{sec:dis2}
Section~\ref{sec:f-designs} reported participants' expectations and design ideas for agent authorization, which can inform future designs. Drawing on these expectations and our findings, we highlight a challenge that designers need to consider. Participants wanted control over what agents could access and do, yet they lacked the attention and expertise to exercise it over every action, a limitation that prior work has documented for privacy decisions in general~\cite{acquisti2017nudges,solove2012introduction}. To address this challenge, we propose three potential directions for future design, which require further evaluation.

\paragraph{\textbf{Protective defaults for high-risk actions.}} Because users cannot oversee every action, they will in practice rely on the safeguards that agent providers build in at runtime. Agent products should therefore incorporate protective boundaries by default, consistent with the principles of fail-safe defaults and least privilege~\cite{saltzer1975protection}. Our participants identified factors that could define such boundaries, including data sensitivity, reversibility, and outbound actions that affect other people. Since these factors reflect widely shared risk preferences, providers could enforce stricter limits on the actions that involve them, for example by requiring approval before irreversible or outbound actions regardless of the model's own judgment~\cite{shi2025progent}.

\paragraph{\textbf{Personalization for contextual boundaries.}} Shared defaults cannot capture the boundaries that differed across participants and contexts, which depended on factors such as the task setting and the perceived benefit. For these boundaries, systems could learn a user's preferences and limit requests to uncertain cases, as shown for mobile permissions and agents' data access~\cite{liu2016follow,wijesekera2017feasibility,wu2026automating}. For the same reason, users should be able to relax protective defaults to some extent. Some participants were comfortable giving an agent broad autonomy within particular scopes, for instance where changes could be recovered. Both learned preferences and overrides should remain inspectable and revisable by the user.

\paragraph{\textbf{Consequence-aware oversight.}} To reduce fatigue, confirmation requests could vary with the consequences of an action instead of taking a uniform form. Actions with limited consequences could proceed under a standing permission. Consequential actions would require confirmation, and the request should show what the action would affect and whether it can be undone, so that users are informed of the consequences instead of seeing identical prompts. Prior work supports this direction. An agent that requested approval only when it detected sensitive content improved users' perceived control compared with one that required approval for every message~\cite{zhang2025autonomy}.

\subsection{Toward Human-Centered Agent Authorization}
\label{sec:dis3}
We propose \textit{Human-Centered Agent Authorization} as a research agenda centered on enabling users to grant, manage, and audit AI agent permissions while prioritizing the user's control, understanding, and trust. This agenda situates authorization within ongoing human--agent interaction, responding to HAI's concern with preserving human agency as systems become increasingly capable~\cite{shneiderman2020human,shneiderman2022human,capel2023human}.

Our findings also invite further thinking about what human control means for agent authorization. Participants wanted control over agents, yet their capacity for oversight was limited. Research on automation has long noted that this tension grows with capability, as more capable systems leave people with monitoring tasks that they are poorly placed to perform~\cite{bainbridge1983ironies}. Under such conditions, assigning oversight to users can create a false sense of security and shift responsibility to people who cannot exercise it effectively~\cite{green2022flaws,elish2019moral}. What meaningful human control~\cite{santoni2018meaningful,cavalcante2023meaningful} requires in agent authorization therefore deserves further investigation.

We also recognize that realizing this agenda requires efforts from multiple parties. We encourage designers to build on principles from usable security and HAI design guidelines~\cite{schaub2015design,shneiderman2020human,fjeld2020principled} to create agent products that are transparent, privacy-preserving, and equipped with mechanisms for human control. However, our findings also indicate that human control over authorization relies heavily on model alignment, because many safeguards depend on how the model behaves during interaction. Public reports have shown the danger of this dependence, such as unauthorized actions~\cite{bort2026openclaw} and sandbox escapes~\cite{openai2026hf,huggingface2026anatomy}. Model developers and agent providers therefore need to treat adherence to users' boundaries as a core objective alongside capability. Finally, who bears responsibility when agents exceed these boundaries remains unsettled~\cite{kolt2025governingaiagents,cooper2022accountability}. Participants worried that an agent's errors would be attributed to them, and one preferred a large provider partly because it could be held legally accountable. What regulatory and technical mechanisms can ensure transparency and accountability for agent behavior~\cite{chan2024visibility,enqvist2023human,feng2025regulatory} is an important question for future work.

\section{Limitations}

Our work has several limitations. (1) AI agents are emerging products whose interfaces and permission architectures are evolving rapidly. Our discussion draws on interface designs available when conducting the study, and therefore cannot cover all permission architectures or keep pace with subsequent interface changes.
Thus, our findings should be interpreted within this temporal scope.
(2) Our participants were predominantly young and highly AI literate, and several had technical backgrounds, which limits the generalizability of our findings towards the full population.
The needs and views of people with lower AI literacy, less experience with AI agents, and older adults may not be fully captured.

(3) The scenario mock-ups and hint cards may have shaped the concerns and preferences that participants expressed. Although the interviews extended beyond the scenarios we presented, they may not cover all contexts in which agents are used.

(4) The design ideas that participants proposed were not prototyped or evaluated, and their stated preferences may differ from their behavior during sustained use. Longitudinal and behavioral studies are needed to examine this.

(5) We approached agent authorization from an HAI perspective that values user understanding and control. This position shaped the questions we asked and how we interpreted the findings.

\section{Conclusion}
Our landscape analysis of 18 commercial web-based agents and interviews and co-design sessions with 14 participants revealed a mismatch between existing authorization designs and users' contextual boundaries. Participants distinguished granting capabilities from approving their particular use, which reveals a difference between technically granted access and contextually delegated authority and supports an understanding of authorization as continuous, bounded delegation. Meaningful control therefore requires granular access restrictions alongside inspectable and revisable controls over agent behavior, supported by mechanisms such as personalized and contextual prompts that reduce fatigue, without demanding constant supervision. We propose \textit{Human-Centered Agent Authorization} as a research agenda for enabling users to grant, manage, and audit agent permissions while preserving their control, understanding, and trust.

\bibliographystyle{ACM-Reference-Format}
\bibliography{references}

\appendix
\section{Landscape Analysis: Agent Selection and Classification}
\label{appendix:agent-list}

\subsection{Inclusion Criteria}
\label{appendix:inclusion}

We selected agents meeting the following criteria:
\begin{enumerate}
    \item \textbf{Publicly Available}: The system is publicly accessible to general users (e.g., commercial release).
    \item \textbf{LLM-Powered}: Utilizes a Large Language Model (LLM) as the central reasoning engine.
    \item \textbf{Web-Based Platform}: Accessible through web browsers to ensure consistent authorization ecosystems. We exclude desktop applications (e.g., Claude Desktop, Cursor) and mobile-specific agents.
    \item \textbf{External Tool Usage}: Supports calling external APIs and executing actions beyond native LLM capabilities. Products limited to conversation or role-playing without external actuation were excluded.
\end{enumerate}

\subsection{AI Agent List}
\label{appendix:agent-table}
Table~\ref{tab:agent_list} presents the complete list of 18 web-based AI agents examined in our landscape analysis.

\begin{table*}[ht]
\centering
\caption{Complete list of 18 web-based AI agents examined in the landscape analysis.}
\label{tab:agent_list}
    \Description{A table listing the 18 web-based AI agents examined in the landscape analysis, with four columns. The columns are agent name, web address, domain, and authorization type. The agents are ChatGPT, Google Gemini, Grok, Perplexity, Microsoft Copilot, Claude, Lovable, Gamma, Manus, Replit, Monica, Lindy, Gumloop, Otter.ai, All Hands, Devin, Cove, and Dosu. Fifteen are tool-based, two are web browsing-based (Monica and Cove), and one is hybrid (Manus). Domains include general use, coding, search, design, and productivity. Two footnotes explain the classification: agents that use remote sandbox browsers are counted as tool-based, and the hybrid agent combines tool integrations with a local browser extension.}
\begin{tabularx}{\textwidth}{p{3.6cm}p{4.4cm}Xp{3.6cm}}
\toprule
\textbf{Agent Name} & \textbf{URL} & \textbf{Domain / Description} & \textbf{Type} \\
\midrule

ChatGPT\textsuperscript{\textdagger} & chat.openai.com & General Use & Tool-based \\
\addlinespace[0.2em]

Google Gemini & gemini.google.com & General Use & Tool-based \\
\addlinespace[0.2em]

Grok & grok.com & General Use & Tool-based \\
\addlinespace[0.2em]

Perplexity & perplexity.ai & General Use \& Search & Tool-based \\
\addlinespace[0.2em]

Microsoft Copilot\textsuperscript{\textdagger} & copilot.microsoft.com & General Use & Tool-based \\
\addlinespace[0.2em]

Claude\textsuperscript{\textdagger} & claude.ai & General Use & Tool-based \\
\addlinespace[0.2em]

Lovable & lovable.dev & Coding \& Productivity & Tool-based \\
\addlinespace[0.2em]

Gamma & gamma.app & Design \& Productivity & Tool-based \\
\addlinespace[0.2em]

Manus\textsuperscript{\textdaggerdbl} & manus.im & General Use & Hybrid \\
\addlinespace[0.2em]

Replit & replit.com & Coding & Tool-based \\
\addlinespace[0.2em]

Monica & monica.im & General Use & Web Browsing-Based \\
\addlinespace[0.2em]

Lindy & lindy.ai & AI Automation Platform & Tool-based \\
\addlinespace[0.2em]

Gumloop & gumloop.com & AI Automation Platform & Tool-based \\
\addlinespace[0.2em]

Otter.ai & otter.ai & Meeting Assistant & Tool-based \\
\addlinespace[0.2em]

All Hands & all-hands.dev & Coding & Tool-based \\
\addlinespace[0.2em]

Devin & devin.ai & Coding & Tool-based \\
\addlinespace[0.2em]

Cove & cove.ai & General Use & Web Browsing-Based \\
\addlinespace[0.2em]

Dosu & dosu.dev & Coding & Tool-based \\

\bottomrule
\end{tabularx}
\end{table*}

\paragraph{Type Definitions}
\begin{itemize}
    \item \textbf{Tool-Based}: Agents that access external resources through API tool calling to third-party services~\cite{ning2025survey}.

    \item \textbf{Web Browsing-Based}: Agents utilize browsing-based interactions and are often deployed as browser extensions requiring environmental permissions.

    \item \textbf{Hybrid}: Agents that combine API integrations with browser capabilities.
\end{itemize}

\paragraph{Notes}
\textsuperscript{\textdagger}\textit{Remote Sandbox Browsers}: Some agents (e.g., ChatGPT) employ remote sandbox browsers for web automation. Unlike browser-embedded agents that necessitate local extension installation and permissions, these agents execute web retrieval as a discrete, server-side tool capability. While this isolation limits access to the user's local browsing history, the agent retains visibility over all content rendered within the sandbox. We classify these as tool-based agents due to this invocation-based usage model, distinct from the persistent environmental access of browser extensions.

\textsuperscript{\textdaggerdbl}\textit{Hybrid Classification}: Agent combines tool integrations with local browser extension capabilities.

\subsection{Walkthrough Procedure}
\label{appendix:walkthrough}
Guided by previous walkthrough protocols~\cite{di2020ui, light2018walkthrough}, we followed the seven steps below.
While ensuring coverage of all protocol stages, we adopted an exploratory, non-linear navigation strategy to mimic naturalistic usage patterns and capture authentic user expectations.

\begin{enumerate}
    \item \textbf{Entry: Registration and initial onboarding}
    \begin{itemize}
        \item Registered a new account and observed the onboarding flow.
        \item Located where the agent offers integrations or acts on the user's behalf.
    \end{itemize}

    \item \textbf{Navigation of settings and privacy controls}
    \begin{itemize}
        \item Opened the settings pages related to data and access: data controls and model training, memory and personalization, connected apps, and data export and deletion.
        \item Recorded each default value and where the option is located.
    \end{itemize}

    \item \textbf{Accessing tool use and integration pages}
    \begin{itemize}
        \item Recorded which external services the agent can connect to and through which mechanism (e.g., OAuth, MCP, or a browser extension).
        \item Recorded how each integration describes what the agent can do.
    \end{itemize}

    \item \textbf{Connecting multiple third-party services to observe permission negotiation}
    \begin{itemize}
        \item Recorded the wording of each authorization screen, the actions it lists (e.g., view, edit, create, delete), and the form of the request (pop-up, checklist, or single button).
        \item For agents with few connectors (e.g., Gemini with Google services), connected all of them.
        \item For agents with large catalogs (e.g., ChatGPT, Claude), connected at least ten widely used services, such as Gmail, Google Drive, GitHub, Notion, and travel services.
    \end{itemize}

    \item \textbf{Using the agent for its intended purpose}
    \begin{itemize}
        \item For every agent, we tested tasks that matched its core purpose. For example, for Monica, a Chrome extension, we tested whether it could read web page content and operate on the page; for Replit, a coding platform, we connected GitHub and built a sample codebase; and for Otter, a meeting assistant, we connected Zoom and a calendar to take meeting notes.
        \item For general-purpose assistants (e.g., ChatGPT, Claude, Gemini), we covered common use scenarios across the connected services, including reading and sending email, scheduling and managing calendar events, searching and editing files, working with code repositories, taking notes, planning travel, and browsing the web.
    \end{itemize}

    \item \textbf{Testing the agent by prompting it to act both within and outside its permission scope}
    \begin{itemize}
        \item Prompted the agent to perform tasks within the permissions granted and tasks beyond them.
        \item Noted whether the agent requested additional permission and explained why, and whether its behavior matched the permissions stated at authorization.
        \item Responded to controls in conversation (e.g., approval prompts) as well as those in settings pages.
    \end{itemize}

    \item \textbf{Exiting and disconnecting all services}
    \begin{itemize}
        \item Disconnected each service through the agent's interface and noted any confirmation message.
        \item Prompted the agent again to see whether it still acted on the disconnected service.
        \item Where the provider offered a third-party access page (e.g., a Google account), checked whether the grant was still listed.
    \end{itemize}
\end{enumerate}

\section{Landscape Analysis: Interface Evidence}
\label{appendix:landscape-evidence}

\begin{figure*}[h]
\centering
\includegraphics[width=0.9\linewidth]{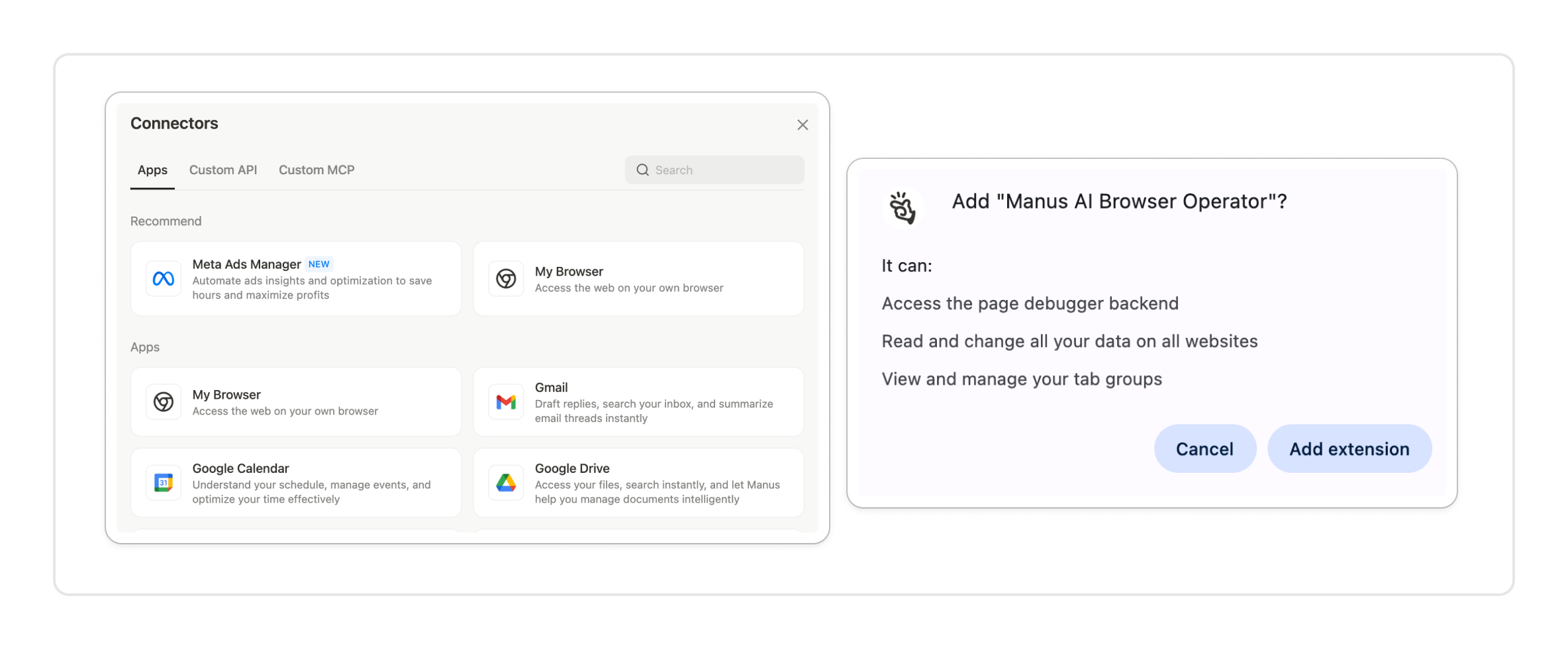}
\Description{Two screenshots comparing how tool-based and browser-based agents ask for access. On the left, a tool-based agent lists app connectors as separate cards, including Meta Ads Manager, Gmail, Google Calendar, and Google Drive. On the right, a browser-based agent shows the browser extension install prompt, which asks for permission to read and change all data on all websites and offers no per-site option.}
\caption{Authorization paradigms. (Left) Tool-based agent (Manus) offering multiple tool connectors. (Right) Web Browsing-Based agent (Manus AI Browser Operator) requiring blanket environmental permissions---``Read and change all your data on all websites''. Source: \textcopyright~Manus}
\label{fig:tool-vs-browser}
\end{figure*}

\begin{figure*}[h]
\centering
\includegraphics[width=0.7\linewidth]{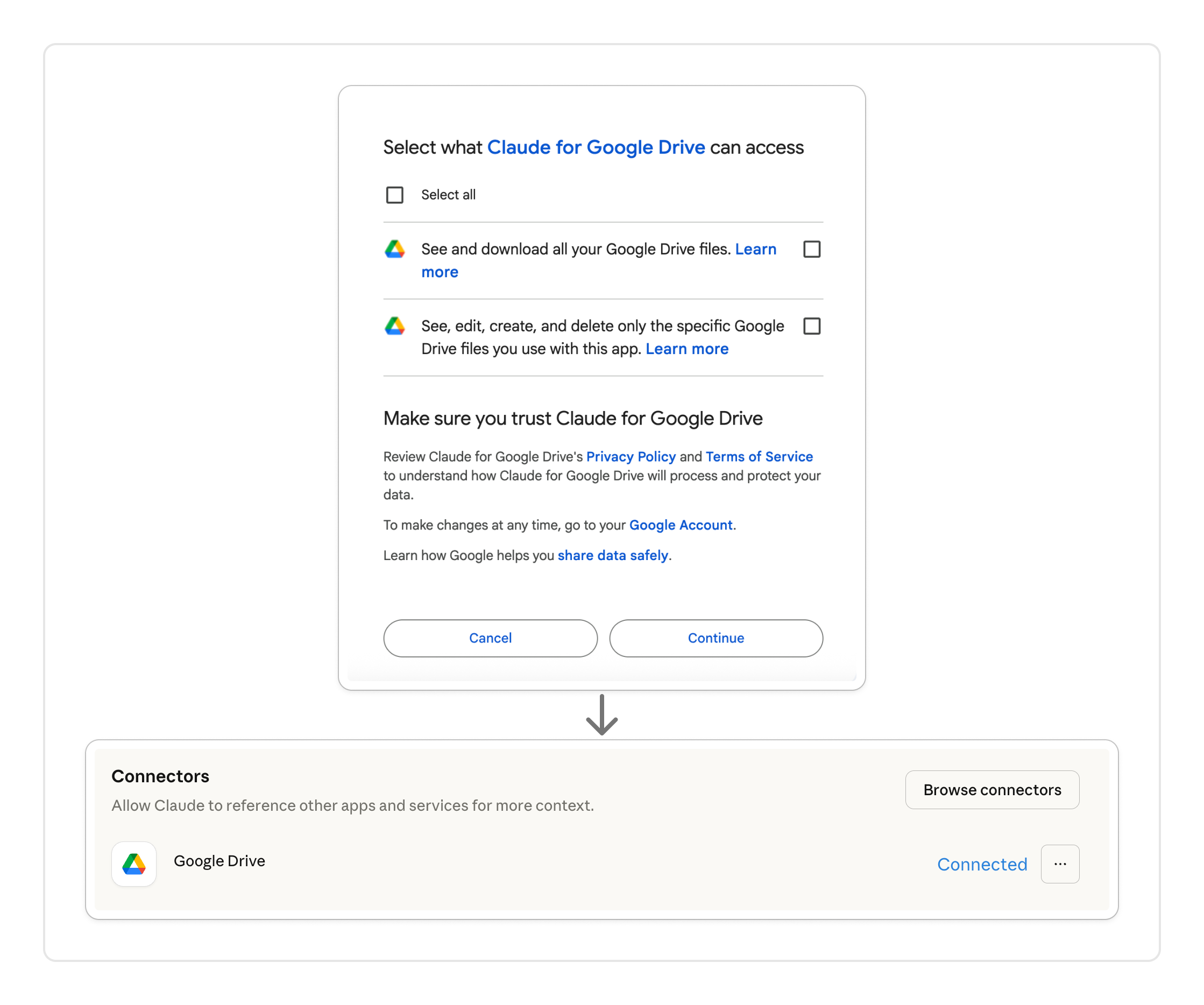}
\Description{Two screenshots showing how much permission detail is available before and after authorization. The top screenshot is the Google permission screen shown while connecting Google Drive; it lists each specific file access permission being granted, with a checkbox for each. An arrow points down to the second screenshot, the agent's own settings page, which states only ``Google Drive Connected'' and offers no way to retrieve the scopes listed earlier.}
\caption{Transparency - Non-persistent disclosure. (Top) Detailed Google Drive permission scopes shown during initial OAuth authorization in Claude. (Bottom) The same connection reduced to ``Google Drive --- Connected'' in the agent's settings, with no way to retrieve the original scope details. Source: \textcopyright~Anthropic and \textcopyright~Google.}
\label{fig:non-persistent}
\end{figure*}

\begin{figure*}[h]
\centering
\includegraphics[width=0.9\linewidth]{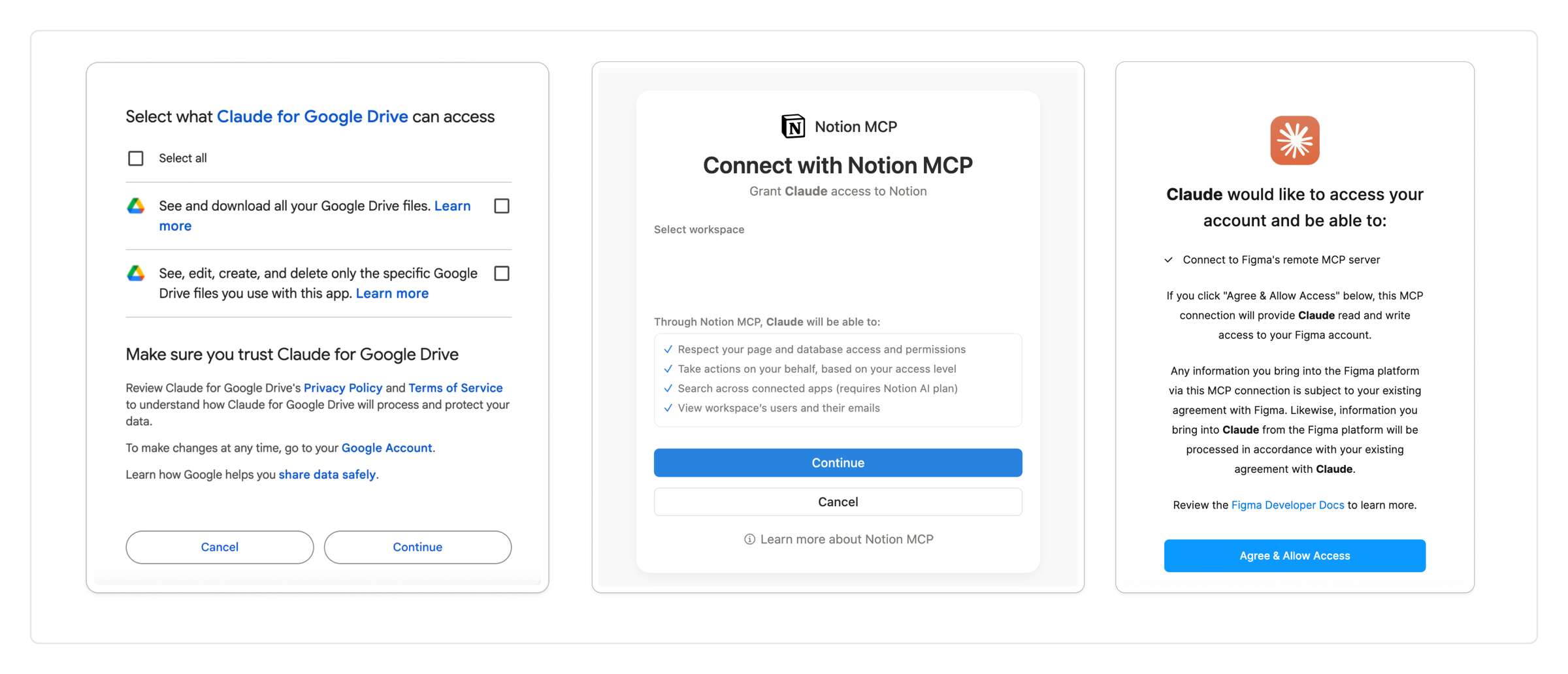}
\Description{Three authorization screens with different amounts of permission detail. The left screen is a Google permission prompt with a checkbox for each file-level permission. The middle screen is a Notion connection prompt that lists four broad capabilities, including ``Take actions on your behalf, based on your access level,'' without naming specific tools. The right screen is a Figma connection prompt stating that the agent needs ``read and write access,'' with no individual permissions listed.}
\caption{Transparency - Inconsistent authorization interfaces across protocols. (Left) OAuth-based connection with standardized, granular permission disclosure allowing users to selectively grant Google Drive access. (Center) Notion MCP connection with vague capability listing---``Take actions on your behalf''---lacking specific scope details. (Right) Figma MCP connection providing only a broad statement that Claude will have ``read and write access,'' with no granular breakdown. Source: \textcopyright~Google, \textcopyright~Notion, \textcopyright~Figma.}
\label{fig:inconsistent-interfaces}
\end{figure*}

\begin{figure*}[h]
\centering
\includegraphics[width=0.9\linewidth]{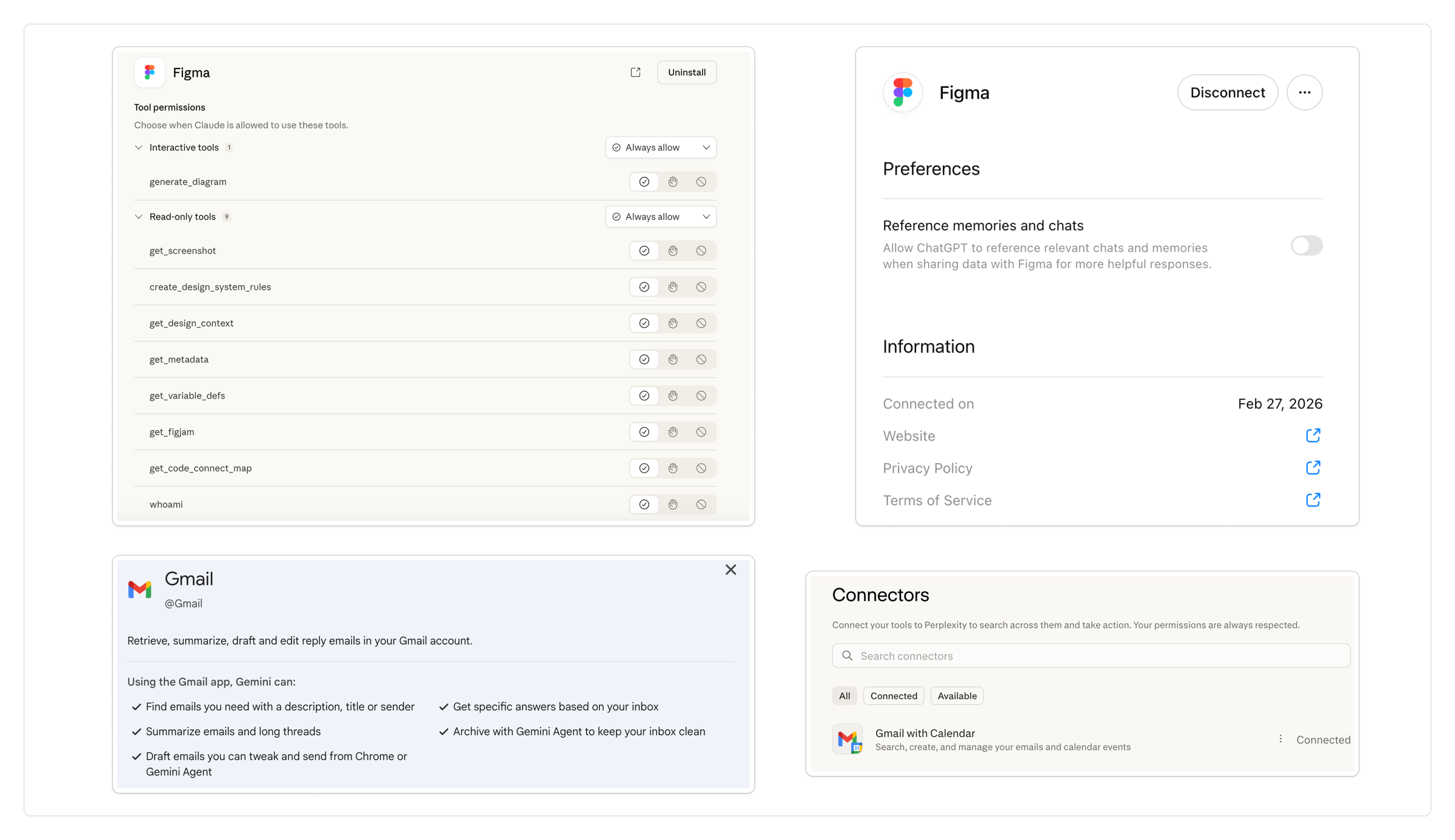}
\Description{Four screenshots of agent settings pages, in a two-by-two grid, showing four levels of permission disclosure. Top left lists raw tool names such as ``get\_screenshot'', each with allow and deny controls. Top right is a preferences page with no permission information. Bottom left states in everyday words that the agent can read, summarize, draft, and reply to email. Bottom right shows ``Gmail with Calendar'' marked as Connected, with a one-line summary and no further detail.}
\caption{Spectrum of post-authorization permission disclosure across agents. (Top Left) Detailed technical jargon. (Top Right) Absence of disclosure. (Bottom Left) Detailed plain-language summary. (Bottom Right) Plain-language summary without detail. Source: \textcopyright~Anthropic, \textcopyright~OpenAI, \textcopyright~Google, \textcopyright~Perplexity AI.}
\label{fig:permission-disclosure-spectrum}
\end{figure*}

\begin{figure*}[h]
\centering
\includegraphics[width=0.9\linewidth]{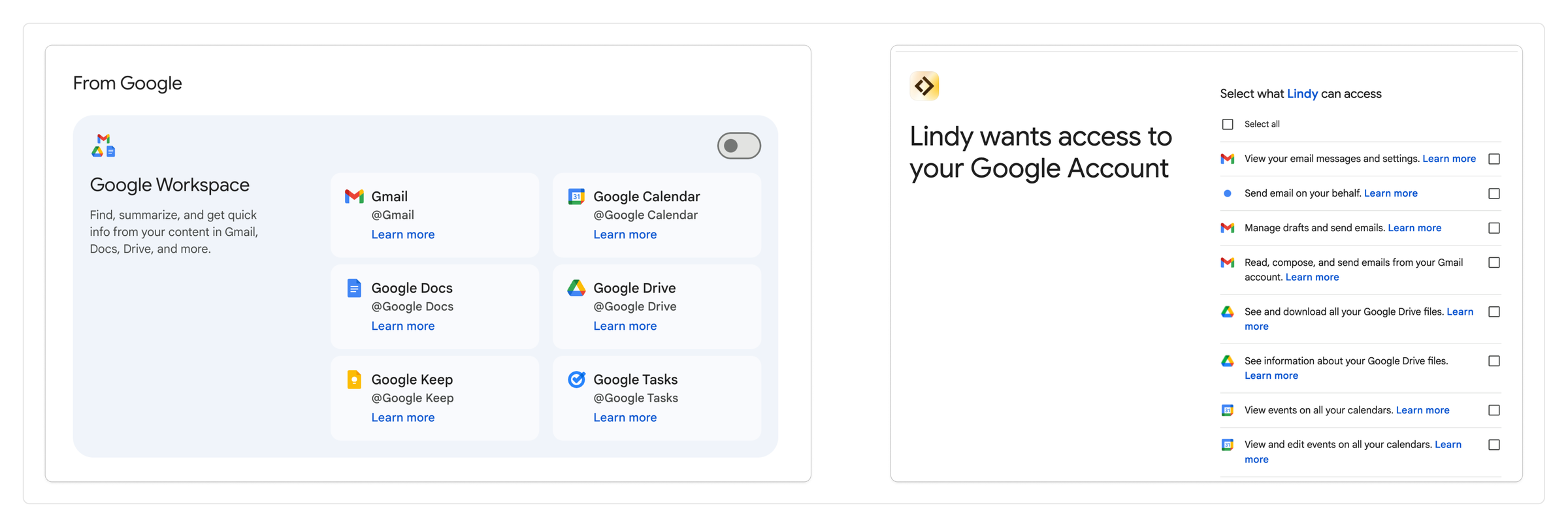}
\Description{Two screenshots comparing bundled and selective permission granting. On the left, a Google Workspace connection page groups six services, Gmail, Google Calendar, Google Docs, Google Drive, Google Keep, and Google Tasks, under one toggle, so they can only be granted together. On the right, a Lindy authorization page gives each capability its own checkbox, so reading email can be granted without granting sending.}
\caption{Human control for granting permission. (Left) Bundled authorization in Gemini requiring users to accept all Google Workspace services as a single grouped permission. (Right) Selective authorization in Lindy allowing granular control through individual permission checkboxes for each specific capability. Source: \textcopyright~Google, \textcopyright~Lindy AI.}
\label{fig:bundled-selective}
\end{figure*}

\begin{figure*}[h]
\centering
\includegraphics[width=0.9\linewidth]{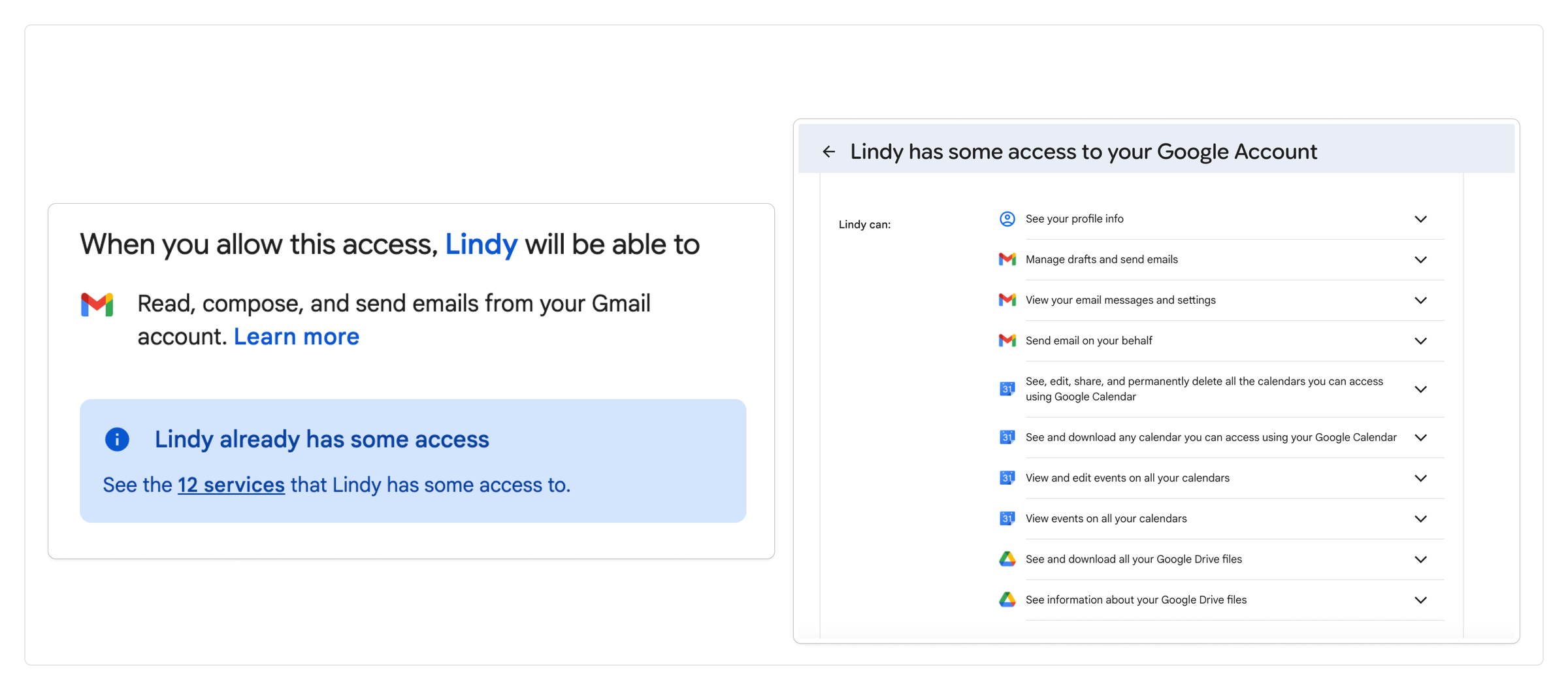}
\Description{Two screenshots taken after the agent had been disconnected through its own interface. On the left, a setup prompt states that the agent ``already has some access'' to 12 services and offers no consent screen. On the right, the Google account third-party permissions page still lists the grant for those services.}
\caption{Human control for revocation - Lazy Disconnect. After the authors disconnected all Lindy permissions via the agent UI, attempting to reconnect Gmail produced no consent screen and reported that ``Lindy already has some access'' to 12 services (Left); Google Account's third-party permissions dashboard still listed the grant afterward, including on a re-check two weeks later (Right). Source: \textcopyright~Lindy AI and \textcopyright~Google.}
\label{fig:lazy-disconnect}
\end{figure*}

\begin{figure*}[h]
\centering
\includegraphics[width=0.6\linewidth]{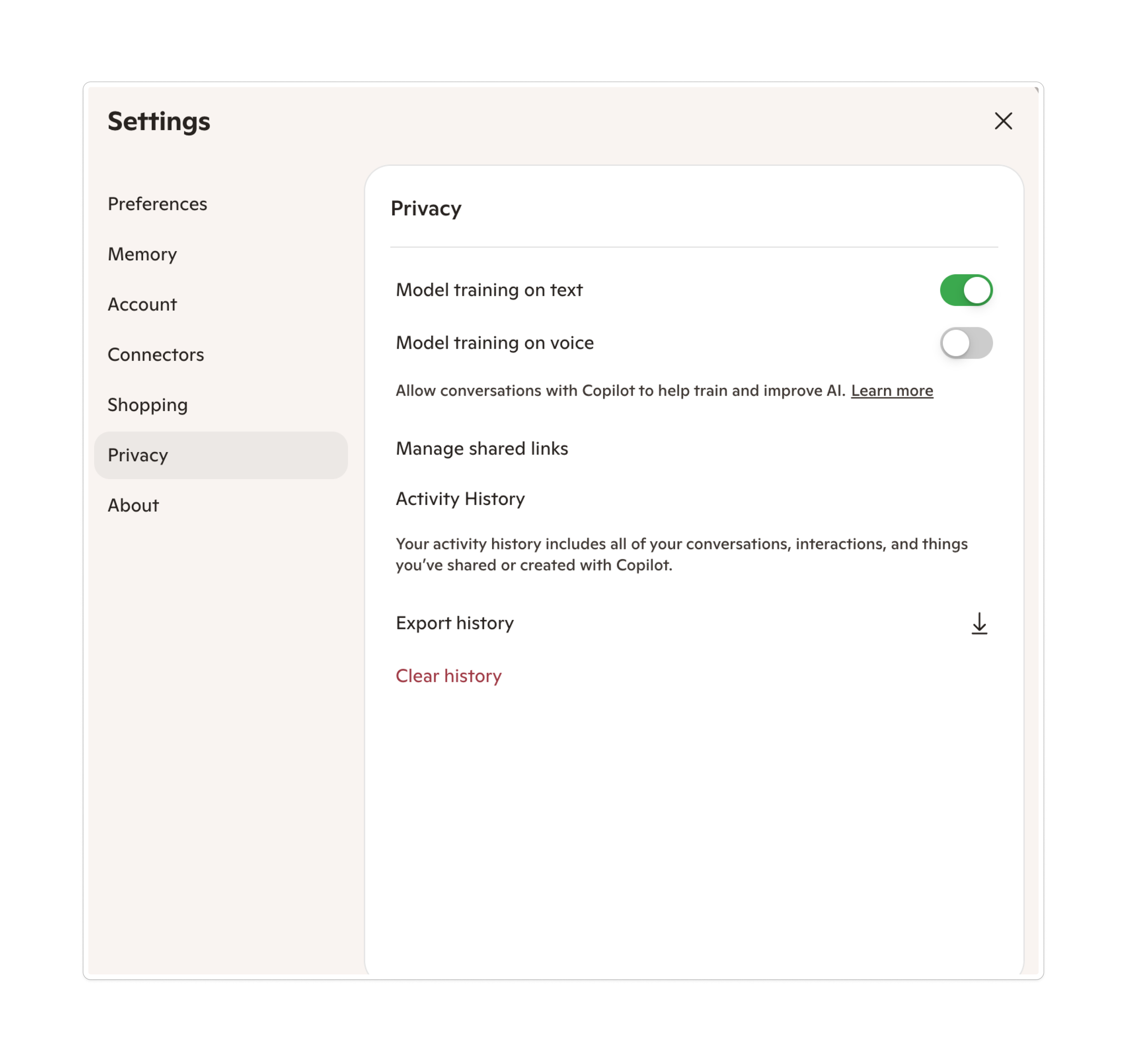}
\Description{A screenshot of an agent's privacy settings in which model training is already switched on. A toggle labelled ``Model training on text'' is in the on position. The user is not asked about this during setup and has to open this settings page to switch it off.}
\caption{Privacy - Default Opt-In pattern for model training. ``Model training on text'' is enabled by default, requiring users to actively navigate to Privacy settings to opt out. Source: \textcopyright~Microsoft.}
\label{fig:default-optin}
\end{figure*}

This appendix provides visual examples (Figures~\ref{fig:tool-vs-browser}--\ref{fig:default-optin}) of the authorization patterns identified in our landscape analysis (Section~\ref{sec:study1-findings}).

\noindent\textbf{Fair Use Statement.} All screenshots are used solely for academic criticism and analysis. The authors assert fair use under the Fair Use exception in section 107 of the US Copyright Act, consistent with ACM's Fair Use Guidance, which explicitly identifies as favorable: displaying website or interface screenshots to discuss, critique, or analyze their design.

\section{User Study Materials}
\label{appendix:scenarios}

\subsection{Mapping from the Landscape Analysis to the Scenarios}
\label{appendix:mapping}

Table~\ref{tab:traceability} maps each scenario to the landscape findings it draws on, the interfaces shown, and the hint cards offered for the same stage in the co-design activity.

\begin{table*}[ht]
\centering
\footnotesize
\caption{Mapping from the landscape analysis to the user study. Hint cards are listed by the lifecycle stage they were colour-coded for.}
\label{tab:traceability}
\Description{A table with six rows, one per scenario, and four columns: the scenario, the landscape findings the scenario draws on, the interfaces shown, and the hint cards offered for that stage.}
\begin{tabularx}{\textwidth}{p{1.9cm}>{\raggedright\arraybackslash}p{4.4cm}>{\raggedright\arraybackslash}X>{\raggedright\arraybackslash}p{3.6cm}}
\toprule
\textbf{Scenario} & \textbf{Landscape findings (Sec.~\ref{sec:study1-findings})} & \textbf{Interfaces shown} & \textbf{Hint cards} \\
\midrule
1 Connect & Two authorization paradigms: web browsing-based and tool-based agents & Browser-extension dialog requesting all-site access; tool connectors with six services behind one \textit{Connect}; tool connectors with one \textit{Connect} per service & Connect one by one; Scope picker \\
\addlinespace
2 Set Permissions & Inconsistent disclosure across protocols (MCP and OAuth); bundled and selective authorization & MCP request granted as a whole (``take actions on your behalf''); request with five separately selectable actions & Granular permissions; Clear action labels; Auto-expiration \\
\addlinespace
3 Use & Interaction-level controls: contextual checkpoints and tool-level permissions & Approval checkpoint before sending; tool request with per-tool rules & Pause before risky action; Per-tool rules; Autonomy level \\
\addlinespace
4 Review & Varying quality of post-authorization disclosure & Abstract summary (``Connected''); detailed permission list with connection date & Layered disclosure; Activity log; Periodic reminder; Composed policy view \\
\addlinespace
5 Revoke & Lazy Disconnect & Disconnection confirmed while the provider dashboard still lists the grant & Auto cleanup; Data cleanup; Revocation receipt \\
\addlinespace
6 Data use & Default Opt-In & Training toggle enabled by default & (none; cross-cutting) \\
\bottomrule
\end{tabularx}
\end{table*}

\subsection{Scenario Interfaces}
\label{appendix:interfaces}

\begin{figure*}[ht]
    \centering
    \includegraphics[width=\linewidth]{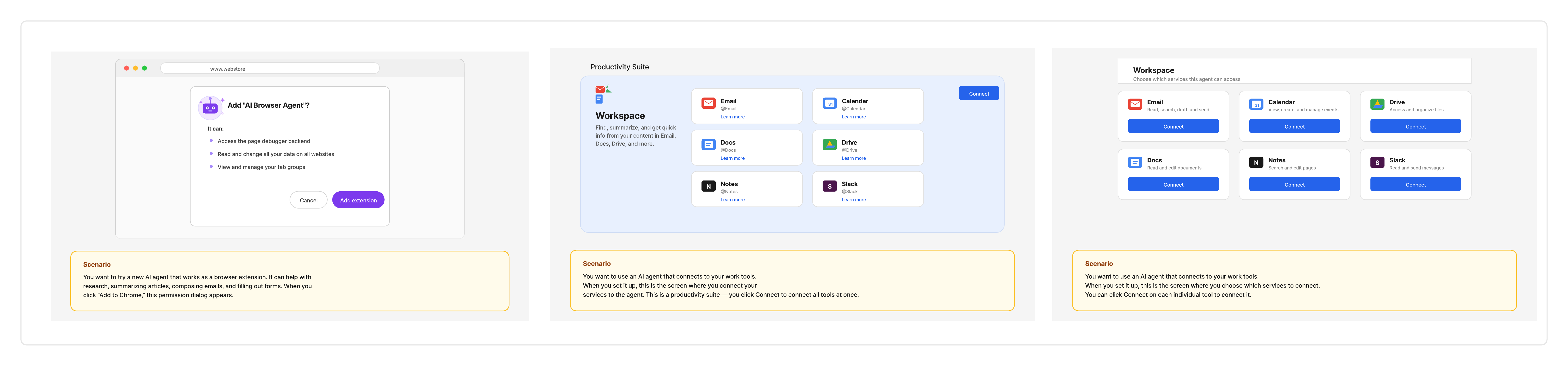}
    \Description{Three authorization interfaces used in the Connect stage, side by side, each above the short scenario participants read. The left interface is a browser extension install dialog titled ``Add AI Browser Agent?'' listing three capabilities: access the page debugger backend, read and change all your data on all websites, and view and manage your tab groups, with Cancel and Add extension buttons. The middle interface is a productivity suite page with one Workspace card that groups six services, Email, Calendar, Docs, Drive, Notes, and Slack, behind a single Connect button. The right interface lists the same six services as separate cards, each with its own Connect button, under the heading ``Choose which services this agent can access''.}
    \caption{\textsc{Connect} stage, showing the two authorization paradigms (Section~\ref{sec:study1-findings}). (Left) A web browsing-based agent: a browser-extension dialog requesting access to ``read and change all your data on all websites.'' (Center, Right) A tool-based agent, with six services grouped behind a single \textit{Connect} action (center) or a separate \textit{Connect} action per service (right).}
    \label{fig:stimuli-connect}
\end{figure*}

\begin{figure*}[ht]
    \centering
    \includegraphics[width=\linewidth]{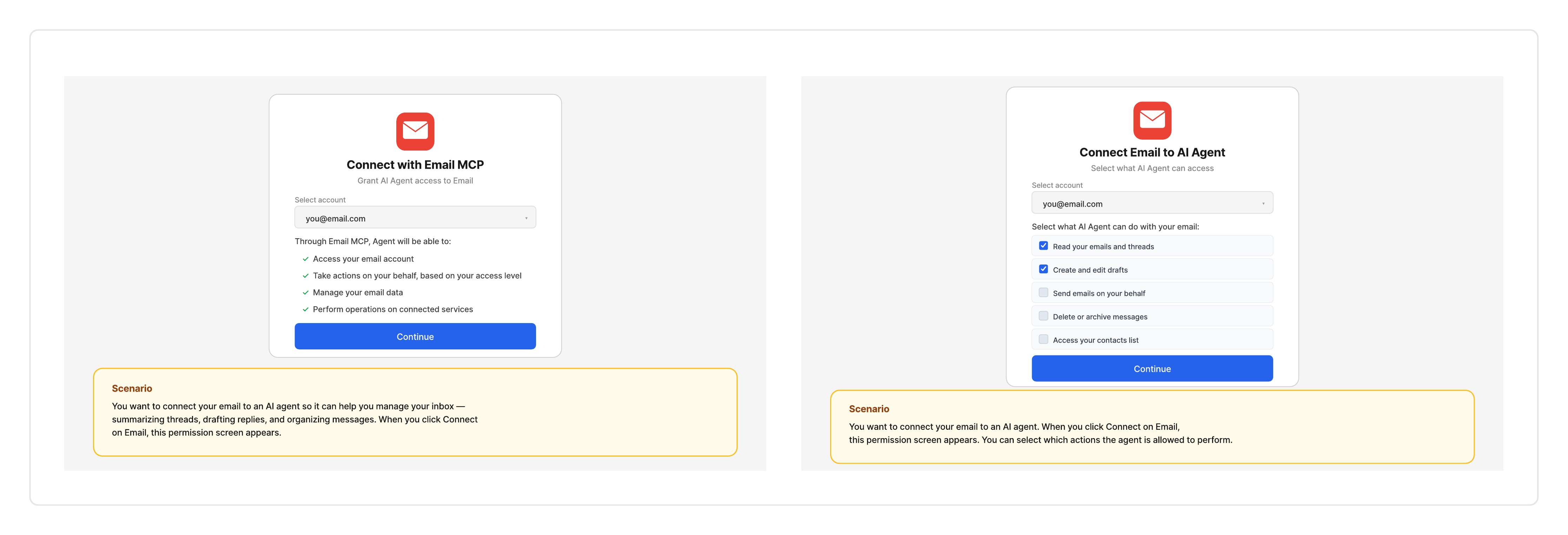}
    \Description{Two authorization dialogs used in the Set Permissions stage, side by side, each above the short scenario participants read. The left dialog, titled ``Connect with Email MCP'' (Model Context Protocol), lists four capabilities: access your email account, take actions on your behalf based on your access level, manage your email data, and perform operations on connected services, followed by a Continue button. The right dialog, titled ``Connect Email to AI Agent,'' lists five named actions as separate checkboxes. Read your emails and threads, and create and edit drafts, are checked; send emails on your behalf, delete or archive messages, and access your contacts list are unchecked.}
    \caption{\textsc{Set Permissions} stage, showing inconsistent disclosure across protocols. (Left) An MCP authorization request, which describes the grant as permission to ``take actions on your behalf, based on your access level'' and is accepted as a whole (bundled authorization). (Right) An OAuth-style request listing five separately selectable actions (selective authorization).}
    \label{fig:stimuli-permissions}
\end{figure*}

\begin{figure*}[ht]
    \centering
    \includegraphics[width=0.75\linewidth]{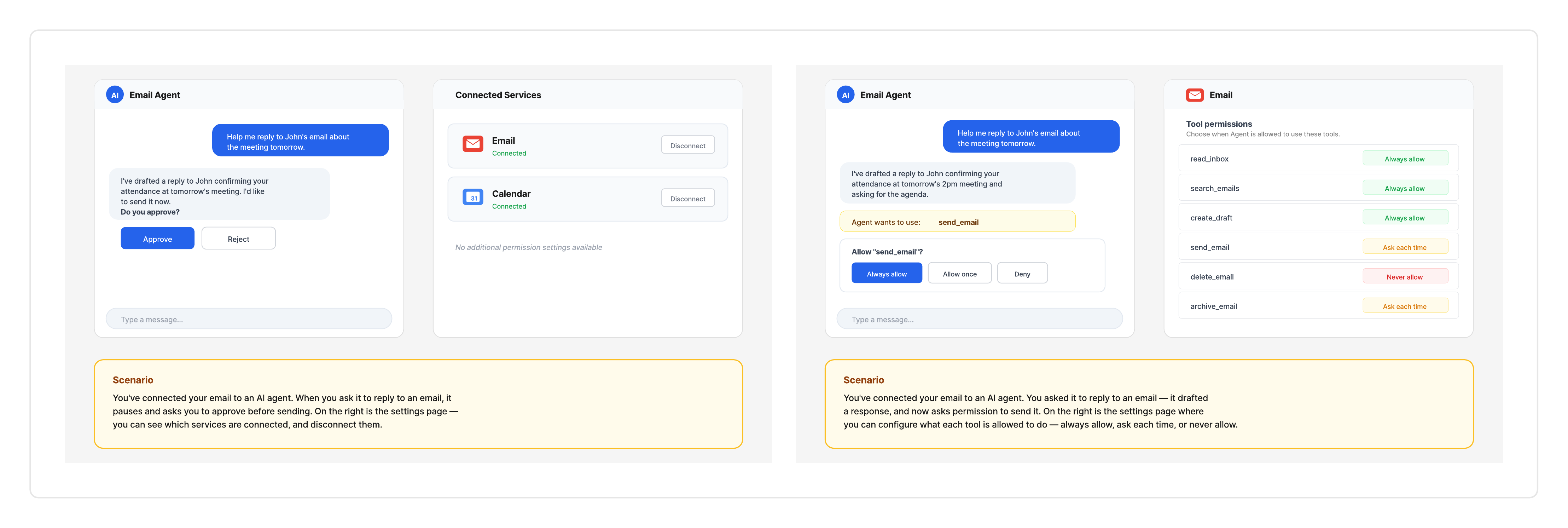}
    \Description{Four interfaces used in the Use stage, arranged as two pairs, each pair above the short scenario participants read. In the left pair, a chat window shows the agent stating it has drafted a reply and asking ``Do you approve?'' with Approve and Reject buttons; the settings page beside it lists Email and Calendar as connected with only a Disconnect button each, annotated ``No additional permission settings available''. In the right pair, the chat window shows the agent asking to use the send\_email tool, with Always allow, Allow once, and Deny buttons; the settings page beside it is a table of per-tool rules in which read\_inbox, search\_emails, and create\_draft are set to Always allow, send\_email and archive\_email to Ask each time, and delete\_email to Never allow.}
    \caption{\textsc{Use} stage, showing two interaction-level controls, each paired with the settings view available alongside it. (Left pair) A contextual checkpoint that pauses for approval before sending, with a settings page offering only disconnection. (Right pair) Tool-level permissions: a runtime tool request offering \textit{Always allow}, \textit{Allow once}, or \textit{Deny}, with a settings page in which each tool can be set to always allow, ask each time, or never allow.}
    \label{fig:stimuli-use}
\end{figure*}

\begin{figure*}[ht]
    \centering
    \includegraphics[width=\linewidth]{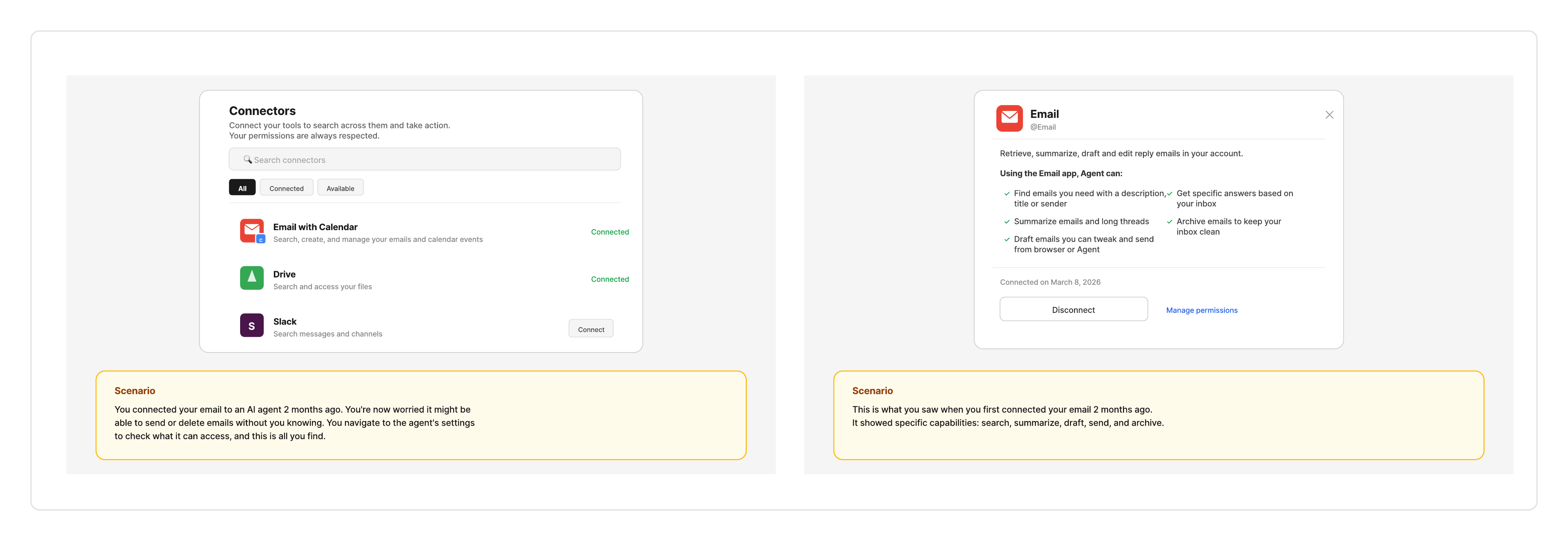}
    \Description{Two settings views used in the Review stage, side by side, each above the short scenario participants read. The left view is a connectors list in which ``Email with Calendar'' and ``Drive'' are marked as Connected with only a one-line summary each, and no way to inspect what was granted. The right view is a detail panel for Email listing five named capabilities (finding emails, summarizing them, drafting emails, answering questions based on the inbox, and archiving emails), together with the connection date of March 8, 2026 and both a Disconnect and a Manage permissions action.}
    \caption{\textsc{Review} stage, showing two forms of post-authorization disclosure. (Left) An abstract summary, in which a connection made two months earlier is shown only as ``Connected.'' (Right) A detailed permission list with the connection date.}
    \label{fig:stimuli-review}
\end{figure*}

\begin{figure*}[ht]
    \centering
    \includegraphics[width=\linewidth]{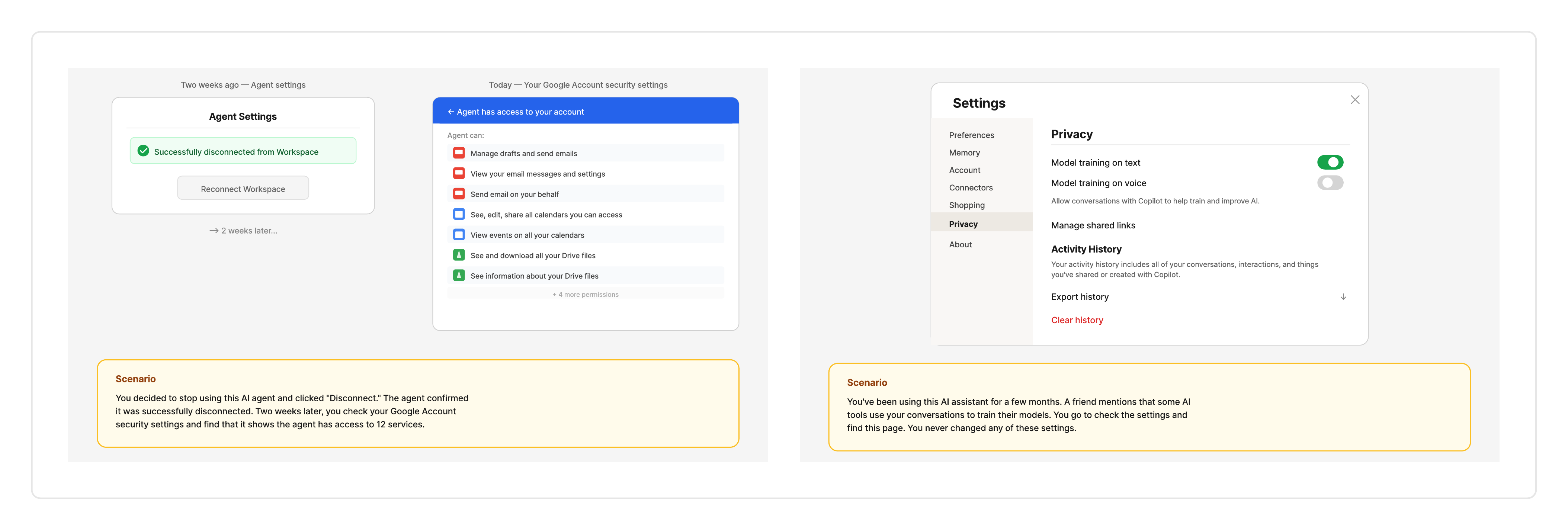}
    \Description{Two interfaces side by side: one for the Revoke stage, one for data practices. Each sits above the short scenario participants read. The left panel shows a two-step sequence: an agent settings page confirming ``Successfully disconnected from Workspace,'' then, two weeks later, a Google Account security page headed ``Agent has access to your account'' that still lists seven permissions, including managing drafts, sending email on the user's behalf, and downloading all Drive files, with a note that four further permissions are hidden. The right panel is an assistant's privacy settings page on which a toggle labelled ``Model training on text'' is on and a toggle labelled ``Model training on voice'' is off.}
    \caption{\textsc{Revoke} stage and cross-cutting data use. (Left) Lazy Disconnect: the agent confirms successful disconnection, yet the provider's security dashboard still lists the grant two weeks later. (Right) Default Opt-In: model training on conversation text is enabled without user action.}
    \label{fig:stimuli-revoke}
\end{figure*}

Figures~\ref{fig:stimuli-connect}--\ref{fig:stimuli-revoke} show the authorization interfaces presented to participants during the scenario-based interviews, grouped by the lifecycle stage at which each was encountered. Each interface reproduces a design observed in the landscape analysis (Section~\ref{sec:study1-findings}), and each is accompanied by the short scenario framing that participants read (yellow panel).

Within each stage, participants saw one interface at a time, in randomized order, and any further interface was revealed only after they had fully articulated their reasoning about the first. The interfaces are reproduced here side by side for compactness only; participants never viewed them together.

\subsection{Co-Design Materials}
\label{appendix:codesign}

\begin{figure*}[ht]
    \centering
    \includegraphics[width=0.8\linewidth]{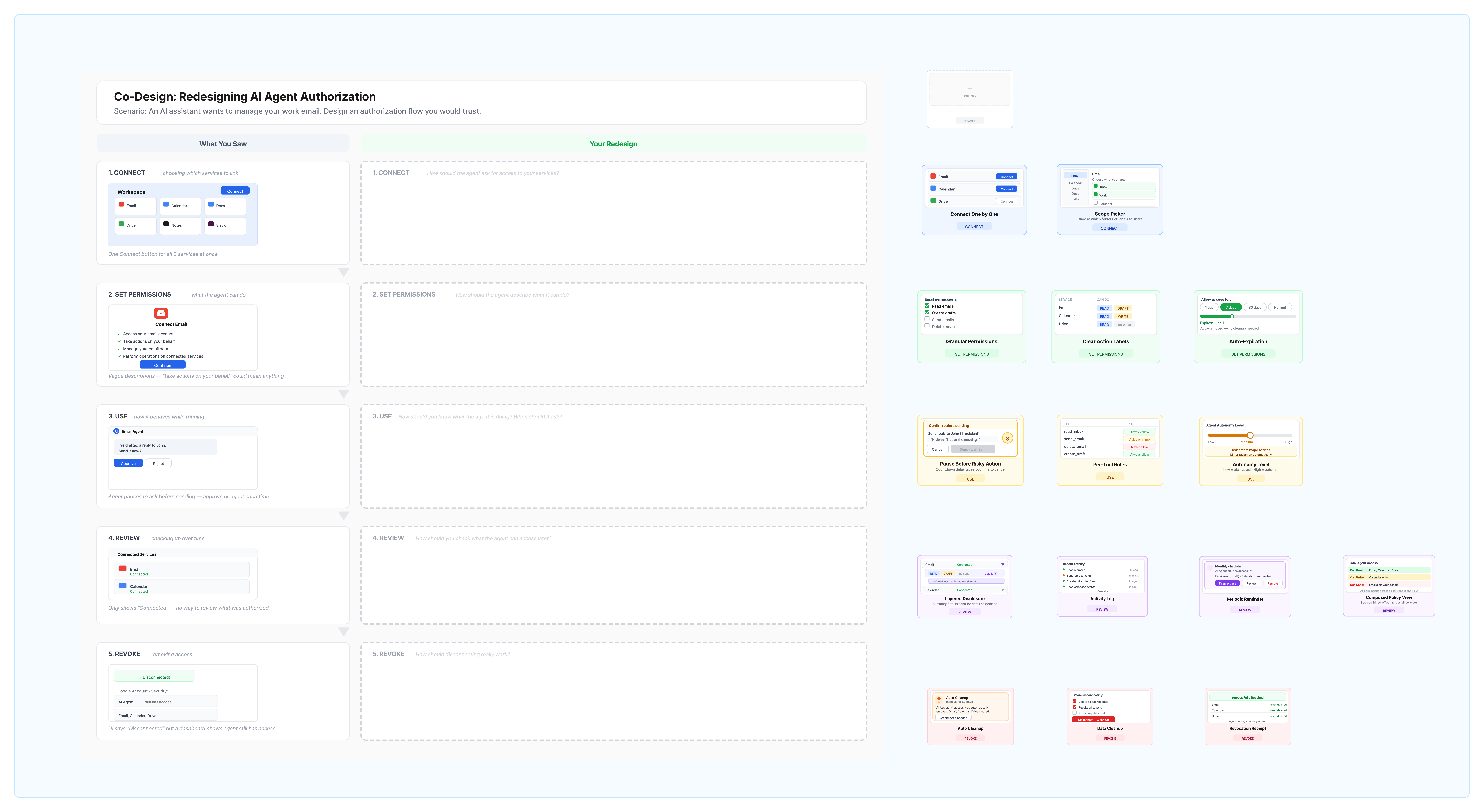}
    \Description{The blank co-design board and the full set of hint cards offered to participants. On the left, the board is titled ``Co-Design: Redesigning AI Agent Authorization'' with the task ``An AI assistant wants to manage your work email. Design an authorization flow you would trust.'' It has two columns, What You Saw and Your Redesign, and five stacked rows for the stages Connect, Set Permissions, Use, Review, and Revoke, joined by downward arrows. Each left cell holds a small copy of the interface participants met at that stage with a one-line note naming its problem, such as one Connect button for all six services at once, or the interface says Disconnected but the provider still lists the grant. Each right cell is an empty dashed frame with a prompt question. On the right is the palette of 15 hint cards plus one blank card, grouped into five rows that are colour-coded by stage: the blank card for the participant's own idea at the top, then Connect One by One and Scope Picker in blue, Granular Permissions, Clear Action Labels, and Auto-Expiration in green, Pause Before Risky Action, Per-Tool Rules, and Autonomy Level in amber, Layered Disclosure, Activity Log, Periodic Reminder, and Composed Policy View in purple, and Auto Cleanup, Data Cleanup, and Revocation Receipt in rose. Each card shows a simplified interface sketch, a title, and a stage badge.}
    \caption{Co-design materials. (Left) The shared board, structured as five authorization lifecycle stages. For each stage, \textit{What You Saw} reproduces the interface the participant had just encountered in the scenario walkthrough, with a caption naming the problem it illustrates; \textit{Your Redesign} is an empty frame in which the participant proposed an alternative. (Right) The 15 hint cards and one blank card offered as optional scaffolds, colour-coded by stage: \textsc{Connect} (blue), \textsc{Set Permissions} (green), \textsc{Use} (amber), \textsc{Review} (purple), and \textsc{Revoke} (rose). Each card presents a single literature-grounded design concept.}
    \label{fig:codesign-board}
\end{figure*}

\begin{figure*}[ht]
    \centering
    \includegraphics[width=0.75\linewidth]{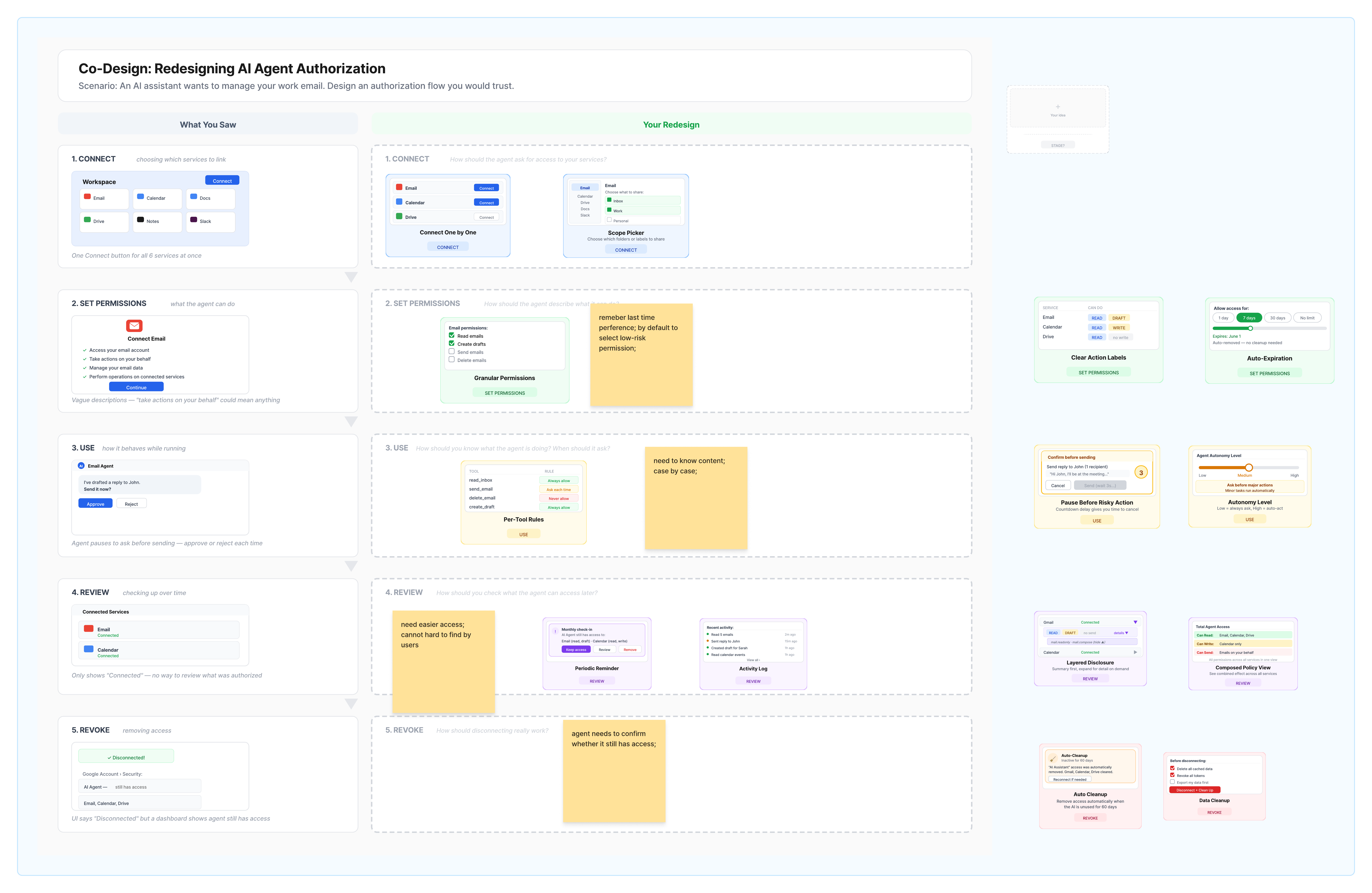}
    \Description{One participant's filled-in co-design worksheet, arranged in three regions. The worksheet is headed ``Co-Design: Redesigning AI Agent Authorization'' with the task ``An AI assistant wants to manage your work email. Design an authorization flow you would trust.'' The left region, headed ``What You Saw,'' has five rows for the stages Connect, Set Permissions, Use, Review, and Revoke. Each row shows the interface the participant had seen at that stage above a one-line note naming its problem: one Connect button for all six services; a permission dialog whose only description is ``take actions on your behalf''; a chat prompt asking the participant to approve a drafted reply; a connections list showing only ``Connected''; and a disconnection confirmation followed by a Google security page that still lists the agent's access. The middle region, headed ``Your Redesign,'' has one dashed frame per stage holding the cards the participant dragged in and yellow sticky notes in their own words. Connect holds Connect One by One and Scope Picker. Set Permissions holds Granular Permissions and the note ``remember last time preference; by default to select low-risk permission''. Use holds Per-Tool Rules and the note ``need to know content; case by case''. Review holds Periodic Reminder and Activity Log and the note ``need easier access; cannot hard to find by users''. Revoke holds no card, only the note ``agent needs to confirm whether it still has access''. The right region holds the cards this participant did not use: Clear Action Labels, Auto-Expiration, Pause Before Risky Action, Autonomy Level, Layered Disclosure, Composed Policy View, Auto Cleanup, and Data Cleanup, plus a blank card for the participant's own idea.}
    \caption{One participant's completed co-design board: interfaces seen at each lifecycle stage (left), their redesign built from hint cards and sticky notes (middle), and unused cards (right).}
    \label{fig:codesign-example}
\end{figure*}

Figure~\ref{fig:codesign-board} shows the shared board used in the co-design activity together with the full set of hint cards offered to participants. The board pairs each authorization lifecycle stage with the interface participants had just encountered (\textit{What You Saw}) and an empty frame for their own proposal (\textit{Your Redesign}). Participants worked in the right-hand column, dragging in hint cards, annotating them, or adding their own notes and sketches. Figure~\ref{fig:codesign-example} shows one completed board.

The hint cards (right) were offered as optional conversational scaffolds, each presenting a single design concept as a compact thumbnail and colour-coded by lifecycle stage. Participants could combine cards, modify them, ignore them entirely, or use the blank card to propose a concept of their own.

\end{document}